\pdfoutput=1
\documentclass[sigconf,nonacm,screen]{acmart}
\usepackage{xspace}

\AtBeginDocument{%
  }

\newcommand{\panelautoref}[2]{\hyperref[#1]{\autoref*{#1}#2}}

\newcommand{\definescterm}[2]{\expandafter\newcommand\csname scname@#1\endcsname{#2}}
\newcommand{\scname}[1]{\csname scname@#1\endcsname}
\DeclareRobustCommand{\scterm}[1]{\textnormal{\textit{\scname{#1}}}}
\definescterm{system}{SkillContour}
\definescterm{scope}{Scope}
\definescterm{evidence}{Evidence}
\definescterm{commit}{Commit}

\definescterm{applicability}{Applicability}
\definescterm{procedure}{Procedure}
\definescterm{effect}{Expected effect}
\definescterm{boundary}{Boundary}

\definescterm{patch-patch}{Patch--patch}
\definescterm{patch-skill}{Patch--skill}
\definescterm{skill-replay}{Skill--replay}
\definescterm{skill-skill}{Skill--skill}
\definescterm{replay-replay}{Replay--replay}

\definescterm{skill-list}{Skill List}
\definescterm{version-matrix}{Version Matrix}
\definescterm{evidence-browser}{Evidence Browser}
\definescterm{comparison}{Comparison}
\definescterm{review-actions}{Review actions}
\definescterm{mechanism}{Overall mechanism}
\definescterm{skill-content}{Skill content}
\definescterm{original-text}{Original text}
\definescterm{rationale}{Rationale}
\definescterm{act-on}{Act on}
\definescterm{revision-intent}{Revision intent}

\definescterm{add}{Add}
\definescterm{remove}{Remove}
\definescterm{refine}{Refine}
\definescterm{retry}{Retry}
\definescterm{resynthesize}{Resynthesize}

\definescterm{patch}{Patch}
\definescterm{skill}{Skill}
\definescterm{replay}{Replay}
\definescterm{unrelated}{unrelated}
\definescterm{conflict}{conflict}
\definescterm{unknown}{unknown}
\definescterm{unobservable}{unobservable}
\definescterm{incompatibility}{judged mechanism incompatibility}
\definescterm{replay-failure}{observed replay failure}
\definescterm{coverage}{Skill coverage}
\definescterm{adherence}{Replay adherence}

\definescterm{text-review}{Text Review}
\definescterm{no-skill}{No Skill}
\definescterm{automatic}{Automatic}
\definescterm{text-reviewed}{Text-reviewed}
\definescterm{system-reviewed}{SkillContour-reviewed}

\definescterm{correct}{Correct}
\definescterm{accuracy}{Accuracy}
\definescterm{helped}{Helped}
\definescterm{hurt}{Hurt}

\definescterm{q1}{Ease of learning}
\definescterm{q2}{Library orientation}
\definescterm{q3}{Evidence comparison}
\definescterm{q4}{Diagnostic confidence}
\definescterm{q5}{Evidence sufficiency}
\definescterm{q6}{Proposal scrutiny}
\definescterm{q8}{Preservation control}
\definescterm{q9}{Mental effort}
\definescterm{q10}{Version comparison}
\definescterm{q11}{Commitment confidence}
\definescterm{q12}{Workflow usefulness}
\definescterm{rq1}{Evidence-Grounded Diagnosis}
\definescterm{rq2}{Reviewer-Directed Refinement}

\newcommand{\tool}{\textit{SkillContour}\xspace}

\graphicspath{{figures/}}
\newcommand{\uisymbol}[1]{\raisebox{-0.13em}{\includegraphics[height=0.95em]{figures/ui-icons/#1.pdf}}}
\newcommand{\uilabel}[2]{\mbox{\uisymbol{#1}\hspace{0.16em}#2}}

\definecolor{scdim-applicability}{HTML}{EAF0F9}
\definecolor{scdim-procedure}{HTML}{F0EAF5}
\definecolor{scdim-effect}{HTML}{FAEFE5}
\definecolor{scdim-boundary}{HTML}{E8F2EF}
\DeclareRobustCommand{\dimensionlabel}[1]{%
  \begingroup\setlength{\fboxsep}{0.8pt}%
  \colorbox{scdim-#1}{\uilabel{#1}{\scterm{#1}}}%
  \endgroup}
\begin{document}

\title[\textit{SkillContour}: Steering Agent Skill Consolidation with Behavioral Evidence]{\textit{SkillContour}: Steering Agent Skill Consolidation with Behavioral Evidence}

\author{Yu He}
\orcid{0009-0006-0575-0443}
\affiliation{%
  \institution{Nanjing University}
  \city{Nanjing}
  \country{China}
}
\email{yu\_he@smail.nju.edu.cn}

\author{Weikai Yang}
\orcid{0000-0002-6520-1642}
\authornote{Corresponding author.}
\affiliation{%
  \institution{The Hong Kong University of Science and Technology (Guangzhou)}
  \city{Guangzhou}
  \country{China}
}
\email{weikaiyang@hkust-gz.edu.cn}

\renewcommand{\shortauthors}{He and Yang}

\begin{abstract}
Self-evolving agents consolidate instance-level patches into reusable skills, so later tasks can inherit procedures learned from past failures.
But automatic grouping and synthesis can produce skills that misrepresent their source patches and degrade downstream performance.
We present \tool, a mixed-initiative system for reviewing and steering skill consolidation.
Its key idea is to connect evidence-grounded diagnosis with iterative, reviewer-directed refinement.
\tool aligns source patches, skill instructions, and execution behavior through progressively disclosed comparisons, helping reviewers locate where consolidation breaks down.
Reviewers revise group membership, express what to change or preserve, re-synthesize the skill, and replay the resulting version—repeating this cycle until the evidence supports committing a new version.
A controlled user study with 14 participants indicates stronger perceived support for diagnosis and refinement than text-based review.
A complementary technical evaluation shows that skills from \tool improve downstream task performance over automatically consolidated and text-reviewed skills.

\end{abstract}




\begin{teaserfigure}
  \centering
  \includegraphics[width=\textwidth]{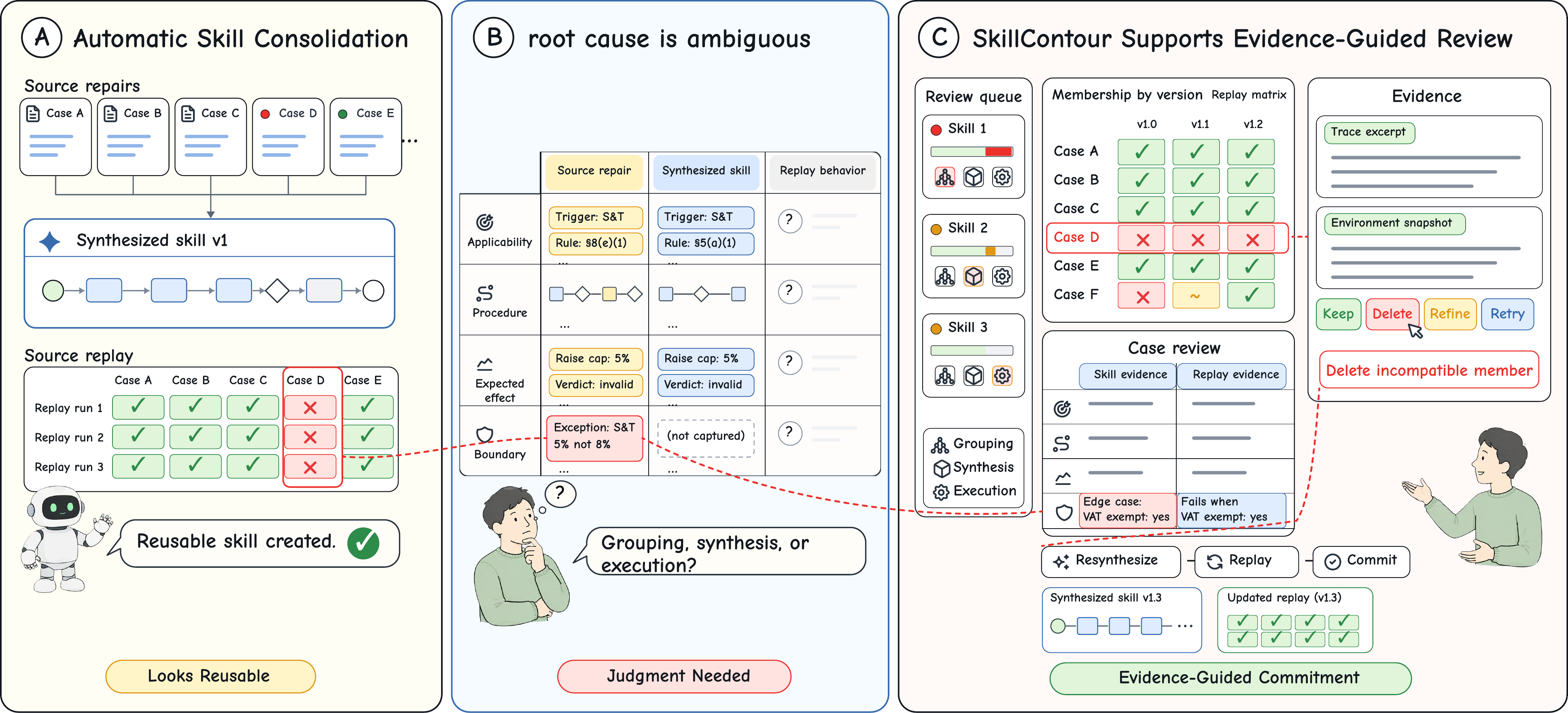}
  \caption{Automatic skill consolidation can hide incompatible reuse
  decisions. \scterm{system} exposes evidence across source repairs, the
  synthesized skill, and replay behavior, enabling a reviewer to diagnose the
  failure, revise skill membership, resynthesize the skill, replay its source
  cases, and commit the updated version.}
  \Description{A three-panel workflow. Panel A shows five source repairs
  consolidated into a synthesized skill, while one source case fails all three
  replay runs even though the result appears reusable. Panel B compares the
  source repair, synthesized skill, and replay behavior across applicability,
  procedure, expected effect, and boundary, revealing a missing boundary
  exception and an ambiguous root cause. Panel C shows \scname{system}'s review
  queue, versioned membership and replay matrix, case evidence, and actions for
  deleting the incompatible member, resynthesizing, replaying, and committing
  an updated skill.}
  \label{fig:teaser}
\end{teaserfigure}

\maketitle

\section{Introduction}
\label{sec:introduction}
Large language model (LLM) agents are increasingly deployed in specialized domains that require domain-specific knowledge and procedures~\cite{wang2023voyager,yang2024sweagent}.
However, many of these constraints, requirements, and procedures remain local to a domain or deployment, and a stronger general-purpose model does not automatically acquire them.
Agent skills have accordingly become a key component of agent harnesses~\cite{wang2023voyager,wang2025agentworkflow,ni2026trace2skill}.
These skills package procedural knowledge that agents can invoke when performing complex tasks~\cite{wang2023voyager,wang2025agentworkflow}.
However, deployment environments continually introduce new tasks, constraints, and failure modes~\cite{wang2023voyager,zhao2024expel,ouyang2026reasoningbank}.
Consequently, skill self-evolution has emerged as an important research direction~\cite{ouyang2026reasoningbank,zhang2026ace}, which continues to evolve the agent skill library from accumulated execution experience.

A common method for skill self-evolution is to distill lessons from individual failed executions into instance-level patches, which function as experiential memory of those failures~\cite{shinn2023reflexion,zhao2024expel,ouyang2026reasoningbank}.
These patches provide targeted procedural guidance for their source failures.
However, instance-level patches are often tied to a particular failure and cannot serve directly as reusable guidance for other tasks.
Recent studies have then explored consolidating instance-level patches into higher-level skills that encode procedures reusable across tasks~\cite{wang2025agentworkflow,ni2026trace2skill,chen2026skillcat,he2026skillcommit}.
These consolidated skills have broader applicability than their source patches.
Beyond supporting transfer, consolidation reduces fragmentation by organizing otherwise isolated patches around shared procedures.
Thus, skill consolidation has emerged as a core mechanism for scaling self-evolving agent systems~\cite{wang2025agentworkflow,ni2026trace2skill,chen2026skillcat,he2026skillcommit}.

However, consolidating instance-level patches into reusable skills is not a simple compression problem.
Existing automated methods use semantic proximity to retrieve and group patches, yet similar wording may encode incompatible procedures and different wording may conceal a shared mechanism~\cite{wang2025agentworkflow,ni2026trace2skill,chen2026skillcat,he2026skillcommit}.
Language models are also used to assess compatibility and synthesize skills, but these judgments remain sensitive to presentation order and superficial cues~\cite{ni2026trace2skill,he2026skillcommit,zheng2023judging,wang2024fair}.
More recent methods validate candidate updates through execution or replay~\cite{chen2026skillcat,he2026skillcommit,yang2026gse}.
Replay adds behavioral evidence, but stochastic outcomes can still make the same candidate appear valid in one execution and invalid in another~\cite{yao2024taubench}.

Because grouping, judgment, and replay can each fail silently, a wrong automated decision is likely to slip through, and it becomes more consequential once consolidated because it is encoded as persistent guidance for many future executions.
As later updates are generated and judged against that guidance, an early error can shape subsequent evidence and compound over time~\cite{xiong2026memory}.
Repeated model assessment does not reliably escape this failure mode because it can reproduce the same judgment biases~\cite{zheng2023judging,wang2024fair}.
Additional replay can reduce uncertainty, but it consumes model calls and execution tokens without identifying whether the error lies in grouping, synthesis, or execution~\cite{chen2026skillcat,he2026skillcommit}.
This leaves two costly outcomes: stopping early can leave a brittle skill whose regressions erase the value of consolidation, whereas continuing until the revision budget is exhausted may still fail to produce a reusable skill.
Escaping this dilemma requires knowing, at each commitment point, whether the evidence actually supports committing, deferring, or rejecting a candidate~\cite{vaithilingam2025semanticcommit,sheng2026dills}.
This is a judgment automated pipelines cannot make on their own, but a reviewer can, given the right evidence.
Prior systems make persistent agent knowledge inspectable toward that end: Memory Sandbox~\cite{huang2023memorysandbox} and Memolet~\cite{yen2024memolet} support memory management, and SemanticCommit~\cite{vaithilingam2025semanticcommit} surfaces conflicts before an intent update is accepted.
AgentLens~\cite{lu2025agentlens} and DiLLS~\cite{sheng2026dills} similarly help developers diagnose a failed run from execution traces.
They do not, however, connect the source patches that justify a skill, the procedure synthesis produced, and the replay behavior that skill induces.
Without that relation, a reviewer cannot tell grouping errors from synthesis omissions or execution failures, and cannot decide whether to commit, defer, or reject the candidate.

To address these challenges, we present \tool, a mixed-initiative framework for reviewing and steering agent skill consolidation.
The key insight underlying \tool is that effective consolidation review can be modeled as an evidence-refinement loop: replay outcomes provide provisional signals about a candidate's abstraction, while reviewer corrections determine what subsequent synthesis and replay should test.
Rather than accepting replay outcomes as correct by default, \tool presents them alongside \scterm{patch-skill} coverage evidence for reviewer interpretation.
Our system structures consolidation review around three linked components: \scterm{scope}, \scterm{evidence}, and \scterm{commit}.
\scterm{scope} maps source patches across candidate skill versions and highlights uncertain or conflicting memberships, enabling reviewers to locate and revise unsupported reuse boundaries.
\scterm{evidence} decomposes candidate coverage and replay behavior across \scterm{applicability}, \scterm{procedure}, \scterm{effect}, and \scterm{boundary} dimensions, helping reviewers distinguish grouping errors, synthesis omissions, and execution failures.
\scterm{commit} stages membership edits and refinement guidance, then resynthesizes and replays affected skill versions so reviewers can compare the resulting evidence before authorizing a persistent library update.

We evaluated \tool through a within-subjects study with 14 participants comparing it with a \scterm{text-review} baseline, followed by deployment of their final skill libraries on complex rule-based reasoning tasks from RuleArena~\cite{zhou-etal-2025-rulearena}.
Participants reported stronger support for evidence-based diagnosis, expressing revision intent, and comparing versions, together with lower mental effort; all 12 paired rating comparisons significantly favored \tool after Holm correction.
With a fixed DeepSeek-V4-Flash executor, \scterm{system-reviewed} libraries achieved 72.70\% mean accuracy ($SD=7.87$), compared with 49.21\% ($SD=5.50$) for \scterm{text-reviewed} and 44.44\% for \scterm{automatic}.
All 14 \scterm{system-reviewed} libraries outperformed both their \scterm{text-reviewed} counterparts and \scterm{automatic}.
The accuracy gains reflected more corrected failures, without evidence of improved regression control.

In summary, our contributions are as follows:
\begin{itemize}
    \item A mixed-initiative evidence-refinement framework for skill consolidation that separates provisional replay evidence from commitment and uses reviewer corrections to guide subsequent synthesis and validation.
    \item An interactive system, \tool, that operationalizes this framework through scope review, evidence inspection, and versioned commitment for reviewer-guided skill refinement and revalidation.
    \item An empirical evaluation that connects consolidation-review behavior with the downstream performance of refined skills through a controlled user study and held-out benchmark deployment.
\end{itemize}

\section{Related Work}
\label{sec:related-work}

\subsection{Agent Skill Learning and Consolidation}
\label{sec:rw-agent-skills}

Agent self-improvement first treated prior executions as episodic evidence that could guide later attempts.
Reflexion~\cite{shinn2023reflexion} stores verbal feedback from trial and error, while \citet{zhao2024expel} distill multiple trajectories into reusable experiential lessons.
ReasoningBank~\cite{ouyang2026reasoningbank} extends this idea by organizing successful and failed reasoning into an evolving memory, and ACE~\cite{zhang2026ace} continually curates the context supplied to a frozen model.
Together, these methods establish that external textual memory can improve an agent without parameter updates.
Their unit of reuse, however, is primarily a reflection, reasoning item, or context entry retrieved for a later task; accumulating such entries does not by itself reveal which experiences instantiate the same procedure.

Procedural-memory research changes the representation from remembered episodes to reusable ways of acting.
Voyager~\cite{wang2023voyager} grows a library of executable programs, whereas Agent Workflow Memory~\cite{wang2025agentworkflow} abstracts recurring action sequences into task workflows.
Memp~\cite{fang2025memp} explicitly studies both step-by-step instructions and higher-level scripts, and Trace2Skill~\cite{ni2026trace2skill} distills trajectory-local lessons into hierarchical skill documents.
These abstractions make experience more compact and transferable, but they also introduce a consolidation decision: evidence from several executions must be grouped under a scope broad enough to be useful and narrow enough to preserve the conditions under which the procedure works.
Recent approaches address this decision with increasingly behavioral evidence.
SkillCAT~\cite{chen2026skillcat} combines contrastive evidence with assessment and topology-aware evolution, while \citet{he2026skillcommit} use cross-replay and full-scope source validation to gate skill expansion.
SkillGen~\cite{ma2026skillgen} measures a generated skill as an intervention through paired executions with and without it, and SkillAdaptor~\cite{yu2026skilladaptor} couples step-level fault attribution with acceptance checks for targeted updates.
Related work on globally reusable coding skills likewise treats transfer, rather than local repair alone, as the objective of skill evolution~\cite{yang2026gse}.

These methods ground consolidation in behavior, but ambiguity remains.
Automated checks still decide which sources belong together, how their shared procedure should be expressed, and how stochastic replay outcomes should affect a persistent update.
More replay can strengthen the evidence, yet a pass or failure alone does not identify whether an error arises from group membership, skill synthesis, or execution.
\tool complements automated skill evolution by making these coupled decisions reviewable: it relates source patches, candidate scope, and replay behavior, then lets reviewers revise the proposed abstraction before authorizing a library-wide commitment.

\subsection{Interactive Management of Persistent Agent Knowledge}
\label{sec:rw-agent-oversight}

As agent memory persists across sessions, interaction research has sought to make the knowledge shaping future responses visible and controllable~\cite{zhang2025memorysurvey,jones2025memoryexpectations}.
Memory Sandbox~\cite{huang2023memorysandbox} first reifies conversational history as objects that users can inspect, summarize, move, and share, while \citet{yen2024memolet} support the deliberate reuse of selected conversational memories across interactions.
Subsequent systems connect such object-level control to a particular consequence.
MemoAnalyzer~\cite{zhang2024memoanalyzer} surfaces sensitive information inferred from accumulated conversations so that users can revise privacy risks, whereas RECALLbot~\cite{jiang2026recallbot} exposes memory references and management controls within a relational chatbot.
Across these systems, the central move is not simply exposing storage: it is giving users a legible object through which they can anticipate and shape how past interaction affects future behavior.

As persistent knowledge grows, isolated object edits become insufficient because one update can conflict with or change the interpretation of many others.
Semantic Commit~\cite{vaithilingam2025semanticcommit} therefore frames memory revision as a commit process that detects semantic conflicts and surfaces downstream impact before an intent update is accepted.
Automated memory systems confront the same scaling pressure from a different direction: RecMem~\cite{dai2026recmem} consolidates recurrent experience to control long-running memory growth, while \citet{xiong2026memory} show that memory-management choices materially alter whether agents follow stored experience.
These findings connect interaction design with consolidation reliability: a persistent artifact must be understandable as stored content and as a cause of later behavior.

Agent skills are a form of persistent knowledge, but their review unit differs from the conversational memories emphasized by prior interfaces.
A memory statement can often be checked against what a user intended to retain; a consolidated skill must additionally be checked against the source patches that justify its scope and the executor behavior it induces.
\tool adapts the transparency and commit-oriented control established by this literature to procedural memory.
It couples membership edits with source evidence, resynthesis, and replay so that a reviewer can assess not only what a skill says, but also why its abstraction is supported and what changes when that abstraction is deployed.

\subsection{Interactive Diagnosis of Agent Behavior}
\label{sec:rw-trace-debugging}

End-task scores reveal whether an agent succeeded but provide little support for locating how its behavior produced that outcome.
Early trajectory tools consequently turn raw event streams into navigable behavioral evidence.
Agent Trajectory Explorer~\cite{desmond2025trajectoryexplorer} supports visualization and feedback over agent trajectories, while \citet{ou2025agentdiagnose} combine competency-oriented metrics with views of action semantics and state transitions.
Visual-analytics systems then organize this evidence at multiple levels.
AgentLens~\cite{lu2025agentlens} builds hierarchical temporal summaries and causal traces for autonomous-agent behavior, and \citet{sheng2026dills} structure multi-agent logs into activity, action, and operation layers so that developers can move from an overview to the context of a failure.
This line of work shows why progressive disclosure is important: useful diagnosis requires both a compressed account of a long execution and access to the underlying events that support it.

A complementary line of tools shortens the path from diagnosis to intervention.
ChainForge~\cite{arawjo2023chainforge} supports visual comparison across prompts, models, and generated outputs, establishing a manipulable workflow for testing hypotheses about LLM behavior.
For agentic executions, AGDebugger~\cite{epperson2025agdebugger} lets developers reset and edit messages while navigating multi-agent histories, whereas \citet{hutter2026agentstepper} introduce breakpoints, stepwise execution, and live modification of prompts and tool calls.
These systems make a local behavioral hypothesis testable by changing the current configuration or rerunning the affected execution.
Their interaction model is well suited to diagnosing an individual trajectory, but consolidation failures span a different causal chain: several source patches determine a candidate skill, the skill changes later executions, and a committed revision persists beyond the inspected case.

\tool builds on progressive trace inspection and interactive intervention while shifting their target from a single run to the lifecycle of a reusable skill.
Its \scterm{evidence} component links replay behavior back to candidate coverage and source patches rather than presenting traces in isolation.
Its \scterm{scope} and \scterm{commit} components then turn a diagnosis into a testable consolidation revision by changing membership or synthesis guidance, replaying the resulting version, and preserving the evidence associated with the final commitment.
The distinction is therefore not that prior debugging systems lack interaction, but that \tool makes interaction consequential at the level where procedural knowledge is consolidated and propagated across future executions.

\section{Motivating Scenario and Design Goals}
\label{sec:motivation-design-goals}

\begin{figure*}[t]
  \centering
  \includegraphics[width=\textwidth]{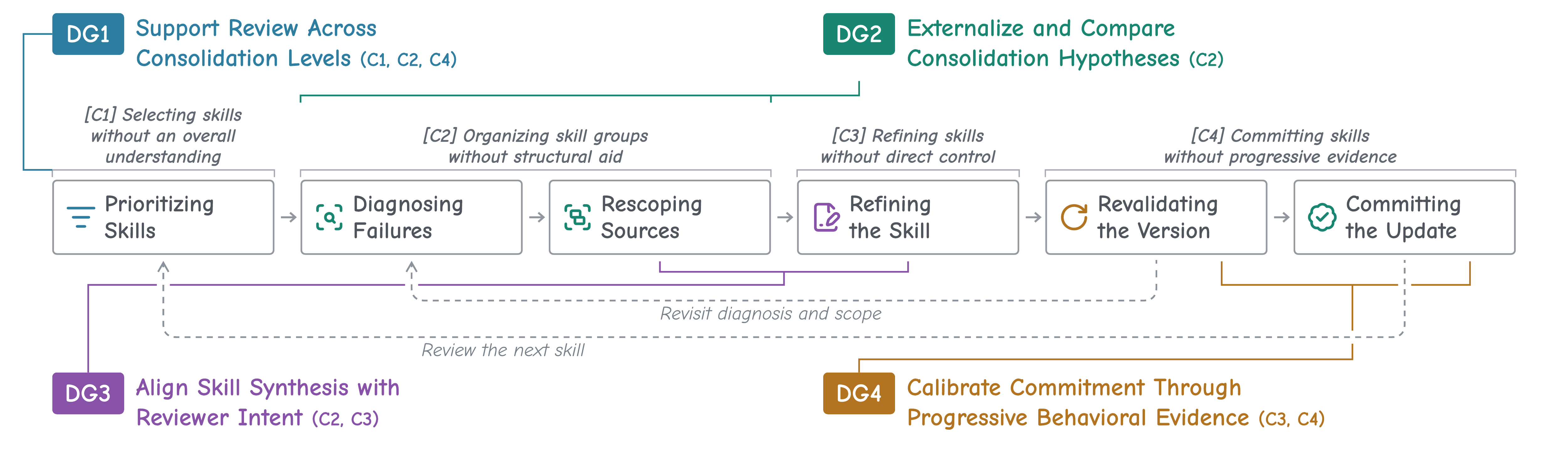}
  \caption{Skill consolidation review with four challenges (C1--C4) and four design goals (DG1--DG4).
  The process follows reviewers as they prioritize candidate skills, diagnose potential grouping, synthesis, or execution failures, rescope source membership, refine the skill, revalidate the resulting version, and authorize a library update.
  Grounded in sensemaking and external cognition~\cite{russell1993sensemaking,kirsh2010external}, DG1 and DG2 support movement between library-level orientation and candidate-level investigation while keeping alternative consolidation hypotheses inspectable and comparable.
  DG3 connects membership changes and refinement constraints to synthesis through mixed-initiative interaction~\cite{horvitz1999mixedinitiative}.
  DG4 supports calibrated commitment through progressive comparison of versions, source-level outcomes, and execution evidence~\cite{lee2004trust,shneiderman1996eyes}, treating automated assessments as provisional rather than definitive judgments.
  Gray brackets locate challenges along the process; colored connectors associate design goals with relevant activities, and parenthetical references identify the challenges each goal addresses.
  Dashed arrows show two review loops: revalidation can reopen diagnosis and scope decisions, while commitment returns the reviewer to the library to select the next skill.}
  \Description{Six icon-labeled activities proceed from prioritizing skills to diagnosing failures, rescoping sources, refining the skill, revalidating the version, and committing the update.
  C1 concerns selecting skills without an overall understanding; C2 concerns organizing skill groups without structural aid; C3 concerns refining skills without direct control; and C4 concerns committing skills without progressive evidence.
  DG1 supports review across consolidation levels and addresses C1, C2, and C4.
  DG2 externalizes and compares consolidation hypotheses and addresses C2.
  DG3 aligns skill synthesis with reviewer intent and addresses C2 and C3.
  DG4 calibrates commitment through progressive behavioral evidence and addresses C3 and C4.
  One dashed loop returns from revalidation to diagnosis; another returns from commitment to prioritization of the next skill.}
  \label{fig:review-design-goals}
\end{figure*}

We follow a representative reviewer to identify difficulties in selecting, organizing, refining, and committing automatically consolidated skills.
The scenario motivates four design goals for mixed-initiative consolidation review.

\subsection{Motivating Scenario}
\label{sec:motivating-scenario}

Elena, an agent engineer, wants to reuse lessons from earlier executions on similar rule-based reasoning tasks.
She uses an automated consolidation process to group instance-level patches by semantic similarity and model-assessed compatibility, then synthesize candidate skills.
Source replay exposes failures and inconsistent behavior among several candidates, prompting her to review the library before using it on future tasks.

\noindent\textbf{\textit{[C1] Selecting skills without an overall understanding.}}
Elena needs to locate candidates with weak source support or replay behavior that conflicts with their proposed scope.
Without a library overview, she must reconstruct these relationships by opening skills and patches individually, making it difficult to prioritize consequential concerns.

\noindent\textbf{\textit{[C2] Organizing skill groups without structural aid.}}
For a questionable skill, Elena considers removing an incompatible patch, adding a residual patch, or comparing alternative groupings.
Successive conversational revisions scatter these alternatives through a linear history, requiring her to reconstruct each candidate's membership before comparing its suitability for synthesis.
An exclusion or addition can change the intended scope even when successive skill descriptions retain similar wording.

\noindent\textbf{\textit{[C3] Refining skills without direct control.}}
After choosing a plausible group, Elena might request:
\begin{quote}
\small\itshape
``Preserve the shared procedure, narrow its applicability, and retain exceptions from the excluded patches~\ldots''
\end{quote}
These interdependent constraints leave her to anticipate how the model will interpret the surrounding context.
The prompt mixes desired changes with preservation requirements, leaving their individual effects on the generated skill difficult to inspect.
She must then check which requirements the revision incorporated and how they affect execution.

\noindent\textbf{\textit{[C4] Committing skills without progressive evidence.}}
Before committing a revision, Elena needs to determine whether it corrected the identified problem and preserved previously valid procedures.
Aggregate replay results can conceal source-level regressions, while raw trajectories make changed behavior difficult to locate.
She needs to trace changed outcomes to the relevant sources and execution steps before judging whether the correction introduced new risks.

\subsection{Design Goals}
\label{sec:design-goals}

We connect these challenges to four design goals, drawing on sensemaking, external cognition, mixed-initiative interaction, and appropriate reliance (\autoref{fig:review-design-goals}).

\paragraph[DG1: Support Review Across Consolidation Levels]{\textbf{\textup{[DG1]} \textit{Support Review Across Consolidation Levels.}}}
\label{sec:dg-coherent-levels}

Review moves among library orientation to prioritize candidates, candidate sensemaking to examine membership and the shared procedure, and behavioral validation and commitment to assess successive versions through source replay.
Contradictory execution evidence can reopen an earlier grouping or synthesis decision.
Sensemaking describes such iteration as organizing evidence into representations and revisiting those representations as new evidence emerges~\cite{russell1993sensemaking,pirolli2005sensemaking}.
Consolidation review should preserve decision context and relational links across these levels, allowing reviewers to change focus without reconstructing the affected skill, sources, and versions (C1, C2, C4).

\paragraph[DG2: Externalize and Compare Consolidation Hypotheses]{\textbf{\textup{[DG2]} \textit{Externalize and Compare Consolidation Hypotheses.}}}
\label{sec:dg-exception-first}

A candidate group is a provisional hypothesis about which sources instantiate a shared mechanism; competing memberships may remain plausible until their behavioral consequences are examined.
Data-frame theory explains this reciprocal process: a frame organizes evidence, while discrepancies prompt its elaboration or replacement~\cite{klein2007dataframe}.
External representations make the resulting alternatives persistent and reorganizable~\cite{kirsh2010external}.
Review should therefore expose scopes as \textit{manipulable hypotheses} linked to patch and replay evidence, keeping automated and reviewer-defined groupings available for comparison rather than presuming either correct (C2).

\paragraph[DG3: Align Skill Synthesis with Reviewer Intent]{\textbf{\textup{[DG3]} \textit{Align Skill Synthesis with Reviewer Intent.}}}
\label{sec:dg-calibrated-evidence}

Membership edits do not fully specify how a skill should change: removing a source may still require preserving a shared step or narrowing an exception.
Mixed-initiative interaction supports redirecting uncertain automation~\cite{horvitz1999mixedinitiative}, and semantic interaction communicates analytic intent through changes to external representations~\cite{endert2014semantic}.
Review should encode membership edits and preserve, revise, and exclude constraints as inspectable synthesis intent, associate that intent with the generated version, and keep it revisable after replay (C2, C3).

\paragraph[DG4: Calibrate Commitment Through Progressive Behavioral Evidence]{\textbf{\textup{[DG4]} \textit{Calibrate Commitment Through Progressive Behavioral Evidence.}}}
\label{sec:dg-testable-refinement}

Appropriate reliance requires understanding automation's capabilities and limits in the current decision~\cite{lee2004trust}; analytic provenance connects outcomes to the evidence and operations behind them~\cite{ragan2016provenance}.
Following overview-to-detail inspection~\cite{shneiderman1996eyes}, review should connect version-level replay summaries to source-level results and trajectories that help locate regressions and distinguish grouping, synthesis, and execution failures.
This progression should support checking a revision's consequences and returning to a previously supported version (C3, C4).
It should foreground evidence relevant to the current judgment while keeping deeper records available on demand.
Automated assessments remain \textit{provisional evidence}, with the reviewer deciding whether they warrant a persistent update.

\section{Skill Consolidation Review Framework}
\label{sec:framework}

\begin{figure*}[t]
  \centering
  \includegraphics[width=\textwidth]{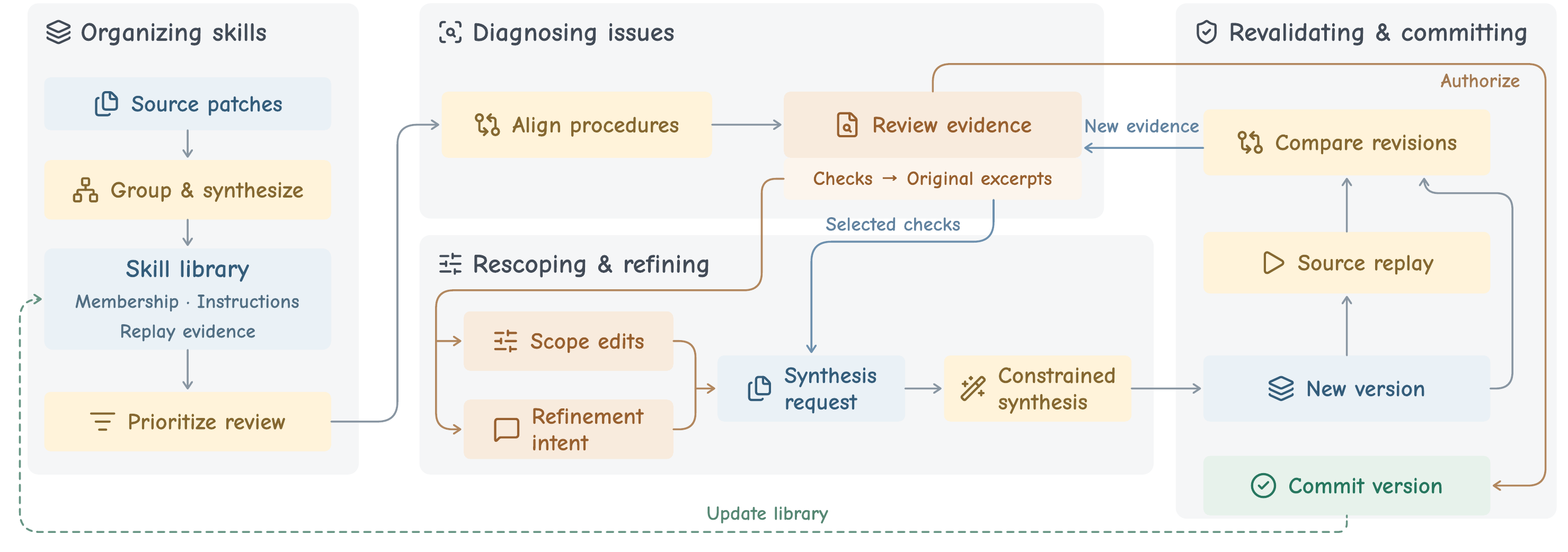}
  \caption{\tool framework for human-guided skill consolidation review.
  Four functional regions connect candidate construction, diagnosis, revision, and commitment.
  \emph{Organizing skills} groups source patches, synthesizes candidate instructions, and prioritizes review using mechanism judgments and replay outcomes.
  \emph{Diagnosing issues} aligns procedural evidence and supports progressive inspection from diagnostic checks to original excerpts.
  \emph{Rescoping and refining} combines reviewer-directed membership edits, refinement intent, and selected checks into a synthesis request that constrains the next skill version.
  \emph{Revalidating and committing} compares revised content and source-replay behavior, returning new evidence to diagnosis before the reviewer authorizes a library update.
  Replay outcomes inform judgment rather than automatically establish correctness or trigger commitment.
  Yellow nodes denote automated processing, blue nodes denote artifacts, orange nodes denote reviewer inspection or input, and green denotes the committed update; pale gray regions group related functions.
  Solid arrows connect processing, evidence, and reviewer decisions.
  The new-evidence feedback path supports iteration on the current candidate, while the dashed green return path updates the library for subsequent review.}
  \Description{A four-region architecture with organizing skills on the left, diagnosing issues above rescoping and refining in the center, and revalidating and committing on the right.
  Source patches flow through grouping and synthesis into a skill library and review prioritization.
  Procedural alignment leads to evidence review, which supplies scope edits, refinement intent, and selected checks to a synthesis request.
  Constrained synthesis produces a new version.
  Both the new version and its source replay feed revision comparison, whose evidence returns to diagnosis.
  A separate authorization path leads from evidence review to committing a version, followed by a dashed return to the skill library.}
  \label{fig:framework-overview}
\end{figure*}

\tool treats consolidation review as two coupled decisions: which source repairs should define a skill, and how their guidance should be generalized.
\autoref{fig:framework-overview} organizes that work into four stages that follow a proposed library through to a committed update.
The framework first constructs candidate skills from source-validated patches and ranks them for review.
It then diagnoses discrepancies among patches, instructions, and executions.
Reviewer-directed membership and content changes become a synthesis request, after which the generated version is revalidated against the requested change and source replay.
This separation makes membership, synthesis, and execution independently reviewable while preserving their dependencies (DG1--DG4).
\autoref{sec:system-interface} describes the interactions through which reviewers inspect and revise them.

\subsection{Organizing Skills for Review}
\label{sec:framework-loop}

Review begins from an automatically constructed library rather than an empty skill document.
This stage first turns source-validated patches into candidate skills, then uses two independent signals to decide which candidates warrant attention.

\paragraph{Formulating Review Candidates.}
Candidate construction produces a reviewable hypothesis: a proposed membership together with synthesized instructions.
We adopt the source-validated instance patches produced by SkillCommit~\cite{he2026skillcommit}, retaining each patch's originating task.
Embedding similarity~\cite{openai2024embeddings} first retrieves related repairs.
An LLM then assesses whether those repairs express a shared procedure.
This assessment makes procedural compatibility, rather than topical resemblance alone, the basis for proposed membership.
Compatible pairwise judgments form candidate groups, while complementary patches remain possible additions rather than silent members.
An author then synthesizes reusable guidance for each group, retaining conditional differences among the member procedures.

Membership and synthesized instructions are recorded separately: membership states which experiences a skill is intended to cover, whereas the instructions express the proposed abstraction.
A reviewer can therefore question the supporting group without conflating that decision with how its guidance was written (DG2).
A title and mechanism summary then support library orientation, and source replay supplies initial evidence of the same candidate's behavior.

\paragraph{Prioritizing Review Skills.}
Once candidates exist, the next decision is where to start.
\tool retains two complementary review signals, \scterm{incompatibility} and \scterm{replay-failure}, because procedural agreement and successful execution answer different questions (DG1).
Following criterion-based LLM evaluation~\cite{liu2023geval}, the compatibility judge distinguishes a shared procedure, compatible conditional variants, and distinct or conflicting mechanisms, retaining a rationale and supporting excerpts.
For a candidate skill $s$ with source patches $G_s$, let $E_s$ contain the patch pairs whose judgments are not marked \scterm{unknown}, and let $R_s$ contain the source cases with completed replay evaluations under $s$.
We summarize the two signals as
\begin{equation}
\begin{aligned}
I(s) &= \frac{|\{(i,j)\in E_s : J(p_i,p_j)\in\mathcal{B}\}|}{|E_s|},\\
F(s) &= \frac{1}{|R_s|}\sum_{i\in R_s}(1-y_i),
\end{aligned}
\label{eq:review-signals}
\end{equation}
where $\mathcal{B}=\{\scterm{unrelated},\scterm{conflict}\}$ and $y_i$ indicates whether the task verifier accepts the replay outcome.
Unknown judgments and pending replays remain separate.
An empty denominator leaves the corresponding signal unavailable.

A high $I(s)$ directs attention to group boundaries, while a high $F(s)$ identifies unsuccessful use on the skill's own sources.
Keeping the profile $(I(s),F(s))$ separate preserves discordant cases: failed replays warrant inspection even for a model-compatible group, and successful replays do not resolve conflicting instructions.
The signals direct reviewers to implicated sources without treating model judgments as calibrated correctness estimates~\cite{zheng2023judging} or execution failures as proof of a grouping defect.
These signals only locate a concern.
The next subsection diagnoses its cause.

\subsection{Diagnosing Consolidation Issues}
\label{sec:framework-evidence}

A review signal identifies a concern but leaves its revision target unresolved.
A failed replay does not say whether to drop a member, restore a constraint, or rerun execution.
We therefore structure diagnosis along two axes: the \emph{relation} specifies which consolidation decision is being examined, and the \emph{dimension} locates the procedural content at issue.
Together, they connect a flagged candidate to a specific, inspectable discrepancy.

\subsubsection{Constructing Diagnostic Evidence}
\label{sec:diagnostic-evidence-construction}

Relations and dimensions play different role.
The former isolates a revision target by choosing which artifacts to compare, and the latter makes those artifacts comparable by procedural role.

\paragraph{Establishing Diagnostic Relations.}
A failed execution may reflect incompatible sources, inadequate synthesis, or departure from appropriate instructions~\cite{liu2026skillrevise}.
Three within-version relations help distinguish these possible revision targets (DG1, DG2).
\scterm{patch-patch} comparison examines source compatibility independently of synthesized wording, providing evidence for membership decisions.
\scterm{patch-skill} comparison examines whether the abstraction retains each source's necessary guidance, including omissions that can occur even within a compatible group.
\scterm{skill-replay} comparison relates prescribed actions to observed execution, locating departures from the guidance rather than attributing every failed outcome to the skill~\cite{lu2026contractskill}.

Once a revision exists, two cross-version relations test its consequences rather than re-diagnosing the original grouping.
\scterm{skill-skill} comparison exposes changes to instructions and membership.
\scterm{replay-replay} comparison examines behavior on the same source case under different versions.
Holding the case fixed avoids conflating version differences with task differences, while retaining both relations separates a textual correction from its observed effect on execution.

\paragraph{Aligning Procedural Evidence.}
A relation names which artifacts to compare.
It does not yet say what to compare them on.
Patches describe local repairs, skills express abstractions, and replays record executions.
We therefore align evidence by procedural role rather than shared entities or wording~\cite{gentner1983structure}, using four dimensions that recur from local repairs to replayed behavior.
\dimensionlabel{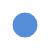} compares starting conditions, distinguishing a shared operation from a shared scope of use~\cite{fikes1971strips,forouzandeh2026macla}.
\dimensionlabel{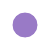} compares checks, calculations, and state updates in sequence, exposing missing or reordered steps despite agreement on the high-level goal~\cite{wang2025agentworkflow}.
\dimensionlabel{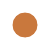} compares the intended state or decision change.
In replay comparisons, it relates that prescribed result to its observed realization~\cite{lu2026contractskill}.
\dimensionlabel{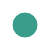} compares exclusions and exceptions separately from positive applicability conditions, making restrictions lost during generalization explicit~\cite{liu2026skillrevise}.

\subsubsection{Linking Assessments to Source Evidence}
\label{sec:diagnostic-evidence-inspection}

The relations and dimensions specify what to examine, but an individual check still has to be challengeable against the original artifacts.
For each relation, an LLM produces dimension-specific checks containing parallel descriptions of the two artifacts, a relation assessment, a rationale, and references to supporting passages.
Each check retains its case and version associations, separating the model's interpretation from the evidence a reviewer can use to challenge it (DG4).
Replay checks need additional constraints because traces are incomplete observations.
For replay comparisons, the analyst aligns decisions, calculations, and state updates, and identifies a first visible divergence where observable.
Addressable text segments provide reference locations rather than imposing sentence-by-sentence correspondence or treating each sentence as a reasoning step.
Behavioral assessments must refer to observed execution, not merely to instructions supplied to the executor.

The system retrieves cited passages from the original artifacts rather than having the model regenerate quotations.
Missing support remains \scterm{unknown} or \scterm{unobservable}: an abbreviated trace alone cannot establish that an action was omitted.
A check can therefore serve both as an inspectable assessment and, when selected by the reviewer, as a traceable evidence reference for refinement.
\autoref{sec:interface-evidence} describes how the interface exposes these records at successive levels of detail.

\subsection{Rescoping and Refining Skills}
\label{sec:framework-refinement}

Diagnosis locates a discrepancy.
It does not yet determine the correction.
The same missing exception may require restoring a constraint or excluding its source from the intended skill.
\tool therefore separates two revision decisions: changing membership, and specifying how the retained scope should be expressed.
Both become part of one synthesis request.

\begin{figure*}[t]
  \centering
  \includegraphics[width=\textwidth]{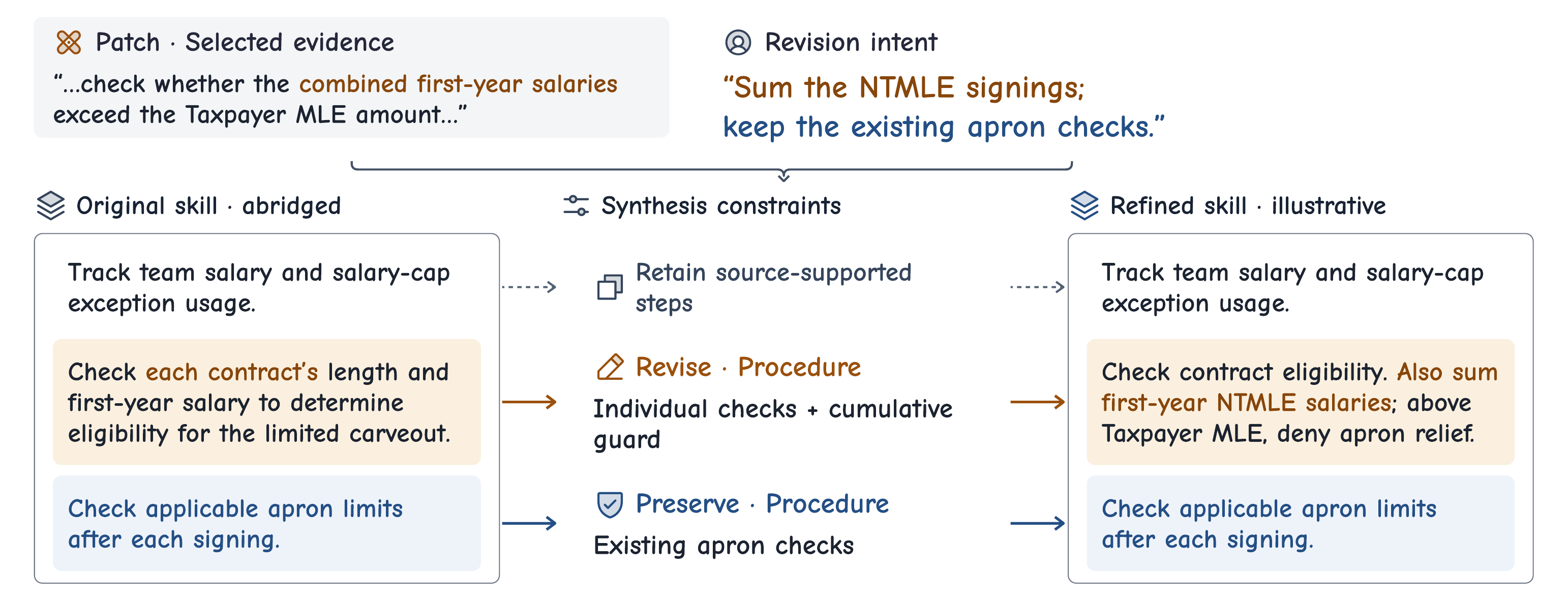}
  \caption{An illustrative example of evidence-guided skill refinement.
  A selected patch highlights a cumulative salary condition missing from the original skill's per-contract eligibility checks.
  The reviewer requests aggregation across Non-Taxpayer Mid-Level Exception (NTMLE) signings while preserving the existing apron checks.
  These inputs become targeted synthesis constraints: retain source-supported steps, add the cumulative eligibility check (orange), and preserve the apron checks (blue).
  Corresponding steps occupy the same positions in the original and refined excerpts, exposing the requested change alongside unchanged guidance.
  The refined wording illustrates the intended revision, not a replay-validated outcome; content and behavioral comparison follow before commitment.}
  \Description{A selected patch excerpt and a reviewer's revision instruction feed synthesis constraints above an aligned comparison of original and refined skill excerpts.
  The first row retains salary and exception tracking.
  The orange second row supplements individual contract checks with a cumulative first-year NTMLE salary check against the Taxpayer MLE threshold.
  The blue third row preserves apron checks after each signing.
  Matching arrows connect each original step through its constraint to the corresponding refined step.}
  \label{fig:intent-guided-refinement}
\end{figure*}

\subsubsection{Evidence-Guided Rescoping}
\label{sec:evidence-guided-rescoping}

Rescoping decides which source repairs the next version should cover.

\paragraph{Recommending Actions.}
To help reviewers choose a next operation, the system maps recorded \scterm{patch-skill} assessments and source replay status onto suggested actions rather than applying those actions automatically.
Missing patch guidance suggests \scterm{refine}.
A conflicting or unrelated repair suggests \scterm{remove}.
Covered guidance with a failed replay suggests \scterm{retry}, while a case without replay prompts execution first.
Unavailable assessments remain pending, and residual patches identified as addition candidates are offered for \scterm{add}.
\scterm{skill-replay} checks help reviewers interpret execution failures but do not directly trigger edits.
This distinction prevents replay failure alone from dictating a membership change.
Reviewers can override the suggested operation.

\paragraph{Revising the Supporting Set.}
Confirmed additions and removals accumulate in a working source set rather than immediately rewriting the executable skill.
Let $G^{(k)}$ denote the parent version's source set, and let $A$ and $D$ denote reviewer-confirmed additions and removals.
The working source set is $G'=(G^{(k)}\setminus D)\cup A$.
Related edits accumulate with their case and parent-version associations until resynthesis (DG2).
Keeping this working set distinct from an executable version allows several source-level decisions to define one revised consolidation hypothesis before generating its instructions.

\subsubsection{Intent-Guided Refinement}
\label{sec:intent-guided-refinement}

After the supporting set is chosen, refinement states how that set should be generalized.

\paragraph{Expressing Revision Intent.}
Membership alone does not specify the intended abstraction: retaining a group may still require a missing condition, while removing a member need not remove a step supported by the remaining sources.
Reviewers combine selected diagnostic checks with instructions about what to preserve, revise, or exclude (DG3).
The checks supply their dimensions, case and version identities, paired descriptions, and available excerpts.
The reviewer supplies the desired change.
Recording these inputs separately allows a reviewer to qualify a model assessment without reconstructing its supporting context or accepting its entire explanation.
\autoref{fig:intent-guided-refinement} illustrates a requested cumulative eligibility check paired with an explicit constraint to preserve existing apron checks.

\paragraph{Constructing the Synthesis Request.}
Scope edits and refinement intent still have to be combined into one authoring request.
The request resolves explicit refinement guidance and membership edits within each of the four diagnostic dimensions.
A dimension with selected findings receives those findings together with the reviewer's instructions.
For a dimension without selected findings, the default depends on scope.
Unchanged membership carries forward the parent version's corresponding guidance.
Changed membership requests re-derivation from retained and added repairs.
Under the latter default, requirements supported only by removed members should be dropped, and additions incorporated where compatible with the retained mechanism.
This conditional default preserves continuity for a targeted refinement while propagating a scope change to dimensions the reviewer has not individually edited.

The request combines the selected patch texts, this dimension-level guidance, and case-specific refinement references.
The author is instructed to satisfy reviewer constraints while preserving compatible source guidance and avoiding unsupported rules or case-specific answers.

\paragraph{Synthesizing a Traceable Revision.}
Resynthesis creates a new candidate associated with its membership, synthesis guidance, parent version, and generation provenance (DG2, DG3).
Retaining the parent and the request makes both the generated change and its intended basis available for subsequent comparison.
The synthesis constraints do not guarantee that the generated instructions satisfy the request.
The candidate proceeds to content and behavioral revalidation.

\subsection{Revalidating and Committing Revisions}
\label{sec:framework-commitment}

A generated version is not yet a library update.
Revalidation first checks whether the new instructions and their source replays match the requested change.
The reviewer then decides whether that version should persist.

\paragraph{Relating Intended and Observed Changes.}
\scterm{skill-skill} comparison checks the revised content and scope against the request.
Source replay records the executor's behavior and verifier outcome for the new version.
\scterm{replay-replay} comparison then examines behavioral differences on a shared source case.
This distinction separates an unrealized instruction change from a correction that appears in the skill but still yields unsuccessful execution (DG3, DG4).
Each replay remains an observation rather than a stable performance estimate.
Unresolved discrepancies return to diagnosis to inform another membership edit, refinement, or replay.

\paragraph{Authorizing a Library Update.}
Passing revalidation still does not write the skill into the library.
The reviewer explicitly commits a chosen version together with its membership, refinement guidance, and replay evidence.
Commitment records that decision separately from generation and revalidation, preserving earlier versions as comparison alternatives (DG2, DG4).
The prototype additionally checks version readiness and source replay outcomes before enabling commitment (\autoref{sec:interface-implementation}).
Meeting those conditions does not itself authorize the update.

\section{System Interface and Implementation}
\label{sec:system-interface}

\begin{figure*}[t]
  \centering
  \includegraphics[width=\textwidth]{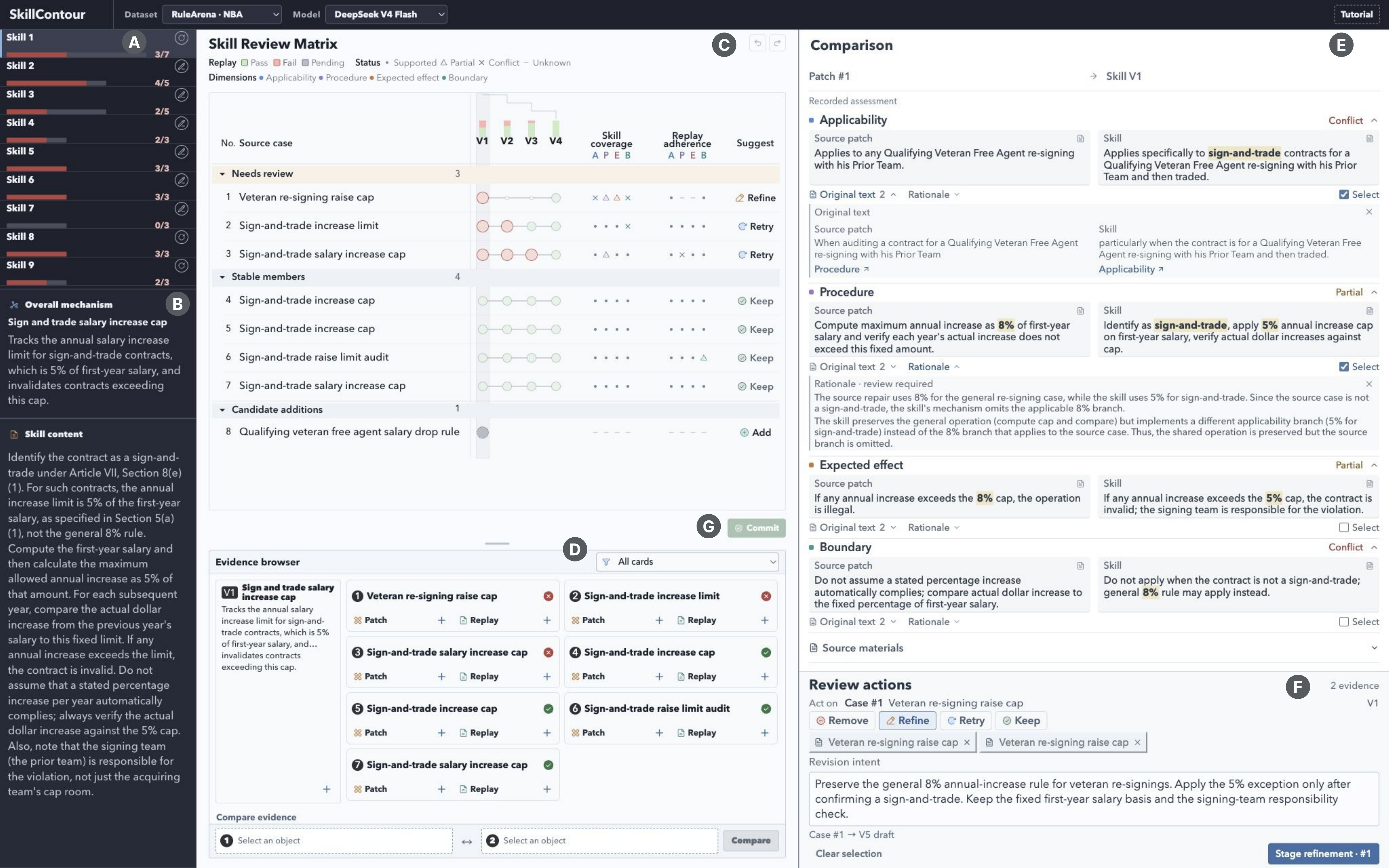}
  \caption{\tool's coordinated review workspace.
  (A) The \scterm{skill-list} summarizes source cases and replay failures.
  (B) \scterm{mechanism} and \scterm{skill-content} retain the selected skill's context.
  (C) The \scterm{version-matrix} compares source membership and replay outcomes across four versions, alongside \scterm{coverage}, \scterm{adherence}, and suggested operations.
  (D) The \scterm{evidence-browser} provides skill, patch, and replay artifacts for comparison.
  (E) The \scterm{comparison} panel aligns evidence across four dimensions, with \scterm{original-text} and \scterm{rationale} expanded.
  (F) \scterm{review-actions} combine selected evidence with the reviewer's refinement intent.
  (G) \scterm{commit} records an eligible reviewed version.
  Version results and review states are simulated for interface illustration.}
  \Description{A three-column interface annotated A through G with white letters on dark gray circles.
  The left column shows a skill list above the selected skill's mechanism and instructions.
  The central matrix aligns seven source cases across versions V1 to V4 and displays coverage, adherence, and suggested actions; an evidence browser sits below it.
  The right column compares a source patch and skill across Applicability, Procedure, \scname{effect}, and Boundary, with an original-text excerpt and rationale expanded.
  Below the evidence, two selected checks accompany an intent to retain the general eight-percent rule while restricting the five-percent exception to sign-and-trade contracts.
  A separate Commit button sits below the matrix.}
  \label{fig:system-interface-overview}
\end{figure*}

\tool organizes review around a persistent version matrix linked to evidence inspection and revision controls (\autoref{fig:system-interface-overview}).
The \scterm{scope} component exposes candidate membership and outcomes, \scterm{evidence} explains selected relationships, and \scterm{commit} turns reviewer decisions into versioned updates.
Their shared skill, case, and version context lets a reviewer investigate a local discrepancy while keeping the affected group and its alternatives visible.

\subsection{Library Orientation and Version Exploration}
\label{sec:interface-scope}

The \scterm{skill-list} (\panelautoref{fig:system-interface-overview}{A}) supports choosing a candidate before opening individual source records.
Segmented marks summarize source-case review states on a shared count scale, exposing both group size and the extent of flagged concerns.
The selected skill's \scterm{mechanism} summary and complete \scterm{skill-content} remain in the left context panel (\panelautoref{fig:system-interface-overview}{B}).
The summary names the central reasoning operation for orientation, while the original instructions support checking its actual conditions and exceptions, following overview-to-detail inspection~\cite{shneiderman1996eyes}.

\begin{figure*}[t]
  \centering
  \includegraphics[width=\textwidth]{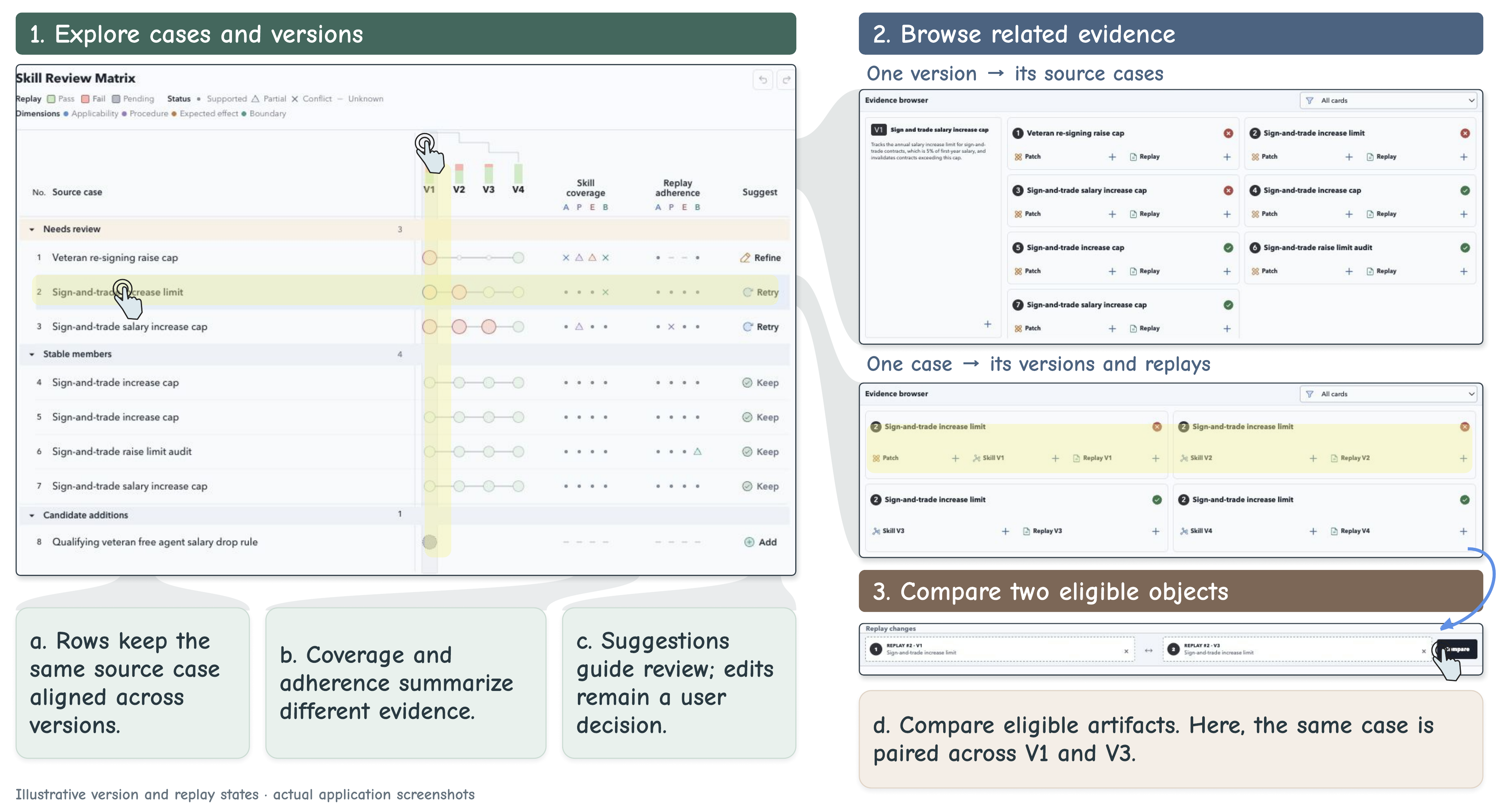}
  \caption{Exploring versions and selecting comparative evidence in \tool.
  (1) Aligned case rows expose membership and replay changes across four skill versions, alongside \scterm{coverage}, \scterm{adherence}, and suggested operations.
  (2) Selecting a version reveals its source cases; selecting a case reveals its artifacts across versions.
  (3) Two comparison slots pair eligible artifacts, here the same case's replays under V1 and V3.
  Version and replay states are illustrative.}
  \Description{An interaction walkthrough with three numbered steps.
  On the left, a matrix aligns source cases across four skill versions and shows separate skill-coverage and replay-adherence summaries and suggested actions.
  Green notes explain row alignment, the distinction between the two summaries, and the reviewer's control over edits.
  Gray expansion bands connect matrix selections to two evidence-browser views on the right: one version across its source cases and one case across versions.
  The bottom right shows two comparison slots containing the same case's V1 and V3 replays.}
  \label{fig:interface-version-exploration}
\end{figure*}

The \scterm{version-matrix} (\panelautoref{fig:system-interface-overview}{C}; \autoref{fig:interface-version-exploration}, step~1) aligns source cases in rows and skill versions in columns.
Membership and replay marks expose changes in scope alongside successful, failed, and pending executions.
Stable case rows make an exclusion or changed outcome locatable across alternatives without reconstructing membership from separate descriptions (DG2).
Unflagged cases remain alongside questionable ones, providing reference cases when considering what a revision should preserve.

For the selected version, separate \scterm{coverage} and \scterm{adherence} summaries distinguish guidance missing from the skill from guidance not followed during replay.
Both use the same four dimension colors, connecting a source-level indication to its detailed evidence.
Suggested operations appear beside these summaries, so the initial recommendation can be inspected against its supporting relationship before the reviewer confirms an action.

\subsection{Selecting Comparative Evidence}
\label{sec:interface-selection}

The \scterm{evidence-browser} (\panelautoref{fig:system-interface-overview}{D}) provides two paths through the matrix's artifacts.
Selecting a case presents its \uilabel{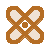}{\scterm{patch}} and \uilabel{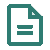}{\scterm{replay}} artifacts across versions; selecting a version presents its \uilabel{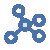}{\scterm{skill}} and source patch and replay artifacts.
The first path holds the case fixed to examine a revision's consequences; the second holds the version fixed to examine consistency across its proposed scope.
Cards preserve case numbers and version labels across views, making these identities explicit when several alternatives are open (\autoref{fig:interface-version-exploration}, steps~2--3).

Users select or drag artifacts into two comparison slots, with eligible partners restricted to the diagnostic relations in \autoref{sec:framework-evidence}.
In particular, replay pairs must concern the same case under different versions, preventing task variation from being presented as evidence of a revision's effect.
The pair opens in the \scterm{comparison} panel while the matrix remains visible.
A matrix dimension mark can also open its \scterm{coverage} or \scterm{adherence} comparison directly: manual pairing supports exploratory comparisons, while this shortcut carries an already identified concern to its evidence.

\begin{figure*}[t]
  \centering
  \includegraphics[width=\textwidth]{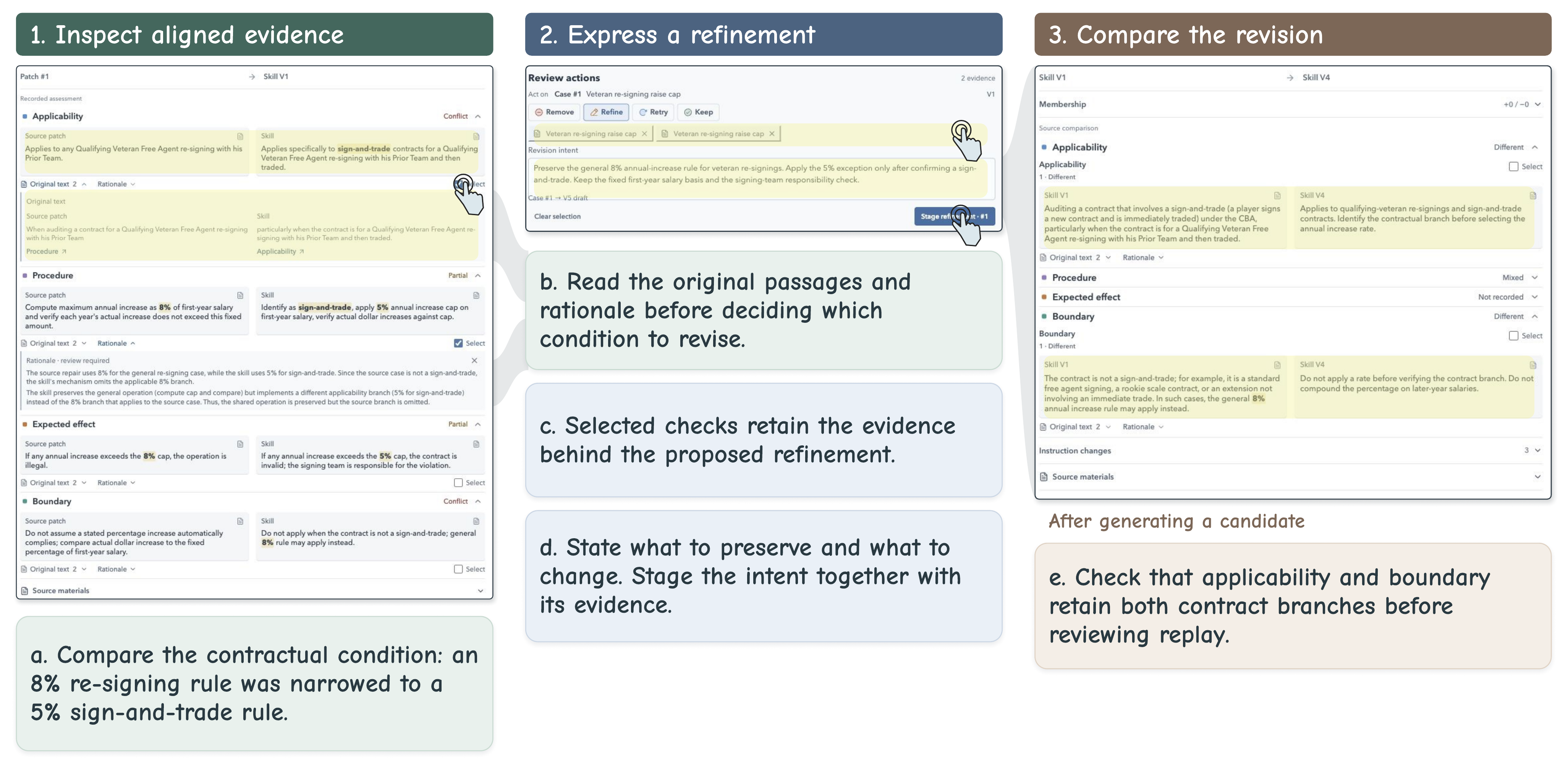}
  \caption{Inspecting evidence and expressing refinement intent in \tool.
  (1) Aligned descriptions, original passages, and rationale expose a mismatch between the general 8\% re-signing rule and a 5\% sign-and-trade branch.
  (2) Selected checks accompany the reviewer's intent when staging a refinement.
  (3) After candidate generation, a \scterm{skill-skill} comparison supports checking the revised \scterm{applicability} and \scterm{boundary} before replay.
  The revised candidate and version outcomes are illustrative.}
  \Description{A three-part walkthrough of evidence inspection and refinement.
  The left panel compares a source patch with skill V1 across Applicability, Procedure, \scname{effect}, and Boundary, with original text and rationale expanded.
  The middle panel retains two selected evidence checks and an intent to preserve the general eight-percent annual increase rule while applying the five-percent exception only to sign-and-trade contracts.
  The right panel compares V1 and an illustrative revised V4, highlighting applicability and boundary changes.
  Pale green, blue, and warm-neutral notes explain the steps, while gray expansion bands connect related modules.}
  \label{fig:interface-evidence-refinement}
\end{figure*}

\subsection{Progressive Evidence Inspection}
\label{sec:interface-evidence}

The \scterm{comparison} panel (\panelautoref{fig:system-interface-overview}{E}; \autoref{fig:interface-evidence-refinement}, step~1) gives all five relations a common inspection structure while retaining the selected artifact identities.
The matrix's colors recur for \dimensionlabel{applicability}, \dimensionlabel{procedure}, \dimensionlabel{effect}, and \dimensionlabel{boundary}, maintaining the link between a compact indication and its expanded checks.
Within a dimension, parallel descriptions align corresponding conditions or operations side by side, even when their source texts differ in length and abstraction.
Highlighted terms expose wording differences, and a separate relation label expresses the assessment.
Separating these encodings permits a visible difference to represent a compatible variation rather than automatically implying an error.

Each check opens from aligned descriptions to \scterm{original-text}, then to the surrounding field or available execution trace.
The descriptions locate the proposed discrepancy; retrieved excerpts support checking the alignment; surrounding context lets reviewers examine whether an apparent omission is addressed elsewhere (DG4).
The \scterm{rationale} is exposed separately so reviewers can inspect the model's explanation against those passages.
Source text remains accessible while analysis is pending or unavailable, preserving inspection independently of a completed automated judgment.

Cross-version comparisons supplement this common structure with the evidence needed to assess a revision.
\scterm{skill-skill} comparison places membership additions and removals alongside instruction differences, making it possible to check whether scope edits are reflected in the wording.
\scterm{replay-replay} comparison presents recorded outcomes and answers before aligned behavioral checks: equal verifier outcomes can conceal a changed decision or procedure.
The progression from outcome to behavior therefore supports examining what changed even when a pass/fail summary does not distinguish the versions.

\subsection{Reviewer-Directed Revision and Commitment}
\label{sec:interface-revision}

The \scterm{review-actions} panel (\panelautoref{fig:system-interface-overview}{F}) keeps the operation target explicit through an \scterm{act-on} case and version selection.
A comparison may contain two plausible targets, so inspecting a pair does not silently assign the operation to the last selected matrix row.
The suggested action initializes an overridable choice; the evidence pair, target, and operation remain distinct decisions.
Placing these controls below the comparison keeps them available as evidence expands.

\paragraph{Staging Scope and Content Changes.}
\uilabel{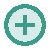}{\scterm{add}} and \uilabel{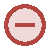}{\scterm{remove}} edit working membership, while \uilabel{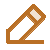}{\scterm{refine}} combines selected checks with a \scterm{revision-intent} field.
Checks appear as removable evidence chips carrying their descriptions and source references; the separate intent field states what should change or remain unchanged.
This arrangement carries the inspected context into refinement without equating selection of a check with acceptance of its entire rationale.
\autoref{fig:interface-evidence-refinement}, step~2, illustrates retaining the general 8\% re-signing rule while restricting the 5\% exception to sign-and-trade contracts.

Confirming an operation stages it in a shared working revision rather than immediately generating instructions.
The staged changes persist as reviewers inspect other sources or skills, allowing several local judgments to form one group-level correction (DG2, DG3).
\scterm{resynthesize} then submits the accumulated edits and guidance through the mechanism in \autoref{sec:intent-guided-refinement}.

\paragraph{Reviewing a Generated Version.}
The candidate appears as a new matrix column beside its parent, making the revision an inspectable alternative rather than replacing the evidence on which it was based.
Reviewers can compare membership and instruction changes before requesting source replay (\autoref{fig:interface-evidence-refinement}, step~3).
Completed replays populate the candidate's outcomes and become available for adherence and same-case comparison.
The interface keeps the next operation tied to the remaining concern: refinement revisits unsatisfactory instructions, whereas \uilabel{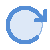}{\scterm{retry}} collects another execution without changing the skill.

\paragraph{Committing a Reviewed Version.}
The separate \uilabel{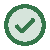}{\scterm{commit}} control (\panelautoref{fig:system-interface-overview}{G}) records an eligible version as the selected update.
A committed marker in the \scterm{skill-list} distinguishes an accepted update from alternatives that were merely generated or inspected, while earlier versions remain accessible.

\subsection{Implementation Details}
\label{sec:interface-implementation}

\tool uses a React and TypeScript frontend, D3-based matrix rendering, and a Python HTTP backend.
The initial library loads recorded grouping, synthesis, and replay artifacts; subsequent synthesis and replay requests run through backend services.
An asynchronous queue caches comparisons by artifact content and relation, associating arriving results with the requested pair rather than the user's current selection.
Working edits remain in the review session; browser storage retains generated branches and committed-version selections, and backend artifacts retain generated content and execution records.

The prototype enables commitment only for a ready version with at least one source member and passing replay results for every current member; pending or failed replays block commitment.
This gate checks source replay completeness and success, while the separate reviewer action authorizes the update.

\section{Usage Scenario}
\label{sec:usage-scenario}

Elena, the agent engineer introduced in \autoref{sec:motivating-scenario}, is reviewing a candidate skill before admitting it to a library for NBA contract reasoning under RuleArena~\cite{zhou-etal-2025-rulearena}.
She wants to determine whether its instructions preserve the procedures needed by its source cases and what, if anything, should change before commitment.
This illustrative walkthrough uses recorded patches, skills, and replay traces; Elena's decisions describe a possible review, not a participant observation.

\paragraph{Finding a Concern Behind Successful Replays.}
Elena opens \textit{Sign and trade salary increase cap} from the \scterm{skill-list}.
Its summary describes checking annual salary increases against a fixed percentage of the first-year salary.
All seven source cases have passing replays, yet the \scterm{version-matrix} flags a coverage discrepancy for \textit{Veteran re-signing raise cap} (\autoref{fig:interface-version-exploration}).
She selects that case to investigate the disagreement before accepting the skill.

\paragraph{Tracing the Missing Condition and the Passing Replay.}
In \scterm{patch-skill} comparison, Elena inspects \scterm{applicability} and the original passages (\autoref{fig:interface-evidence-refinement}).
The patch concerns a qualifying veteran returning to his prior team, whereas the skill requires a \textit{sign-and-trade}, in which the player signs and is immediately traded.
The \scterm{procedure} check exposes the consequence: the patch uses an 8\% annual increase cap, while the skill prescribes 5\%.
Both use the first-year salary as the base, but the skill retains only one contractual branch.
To understand why replay still passed, Elena compares the skill with the execution.
The trace applies 8\% to a \$20 million first-year salary and correctly flags a later increase above the resulting \$1.6 million cap.
The passing answer therefore leaves her concern unresolved: the execution uses a branch absent from the skill.
She next needs to determine whether this source belongs in a different group or whether the shared skill should retain both branches.

\paragraph{Reconsidering the Suggested Removal.}
The system suggests \scterm{remove}, which would exclude the ordinary re-signing case.
Before accepting, Elena pairs its patch with a sign-and-trade patch in the \scterm{evidence-browser}.
Both determine the applicable rate, calculate a fixed cap from the first-year salary, and compare subsequent dollar increases against it.
The conditions selecting 8\% or 5\% differ, but the comparison procedure is shared.
Elena decides to retain the member and choose \scterm{refine}.
Removing it would avoid the mismatch at the cost of discarding a branch she wants the reusable skill to cover.

\paragraph{Turning the Diagnosis into Revision Intent.}
Elena selects the \scterm{applicability} and \scterm{procedure} checks as evidence for refinement (\autoref{fig:interface-evidence-refinement}).
She enters: ``\textit{Preserve the fixed first-year salary comparison. Select 8\% for this qualifying-veteran re-signing branch and 5\% for sign-and-trade. Revise the applicability and exclusions to retain both branches.}''
The selected checks carry the source discrepancy into the request, while her instructions specify the change and what must remain intact.
Keeping all seven patches, she selects \scterm{resynthesize} to request a new candidate.

\paragraph{Setting the Conditions for Commitment.}
Elena identifies two checks needed before accepting the revision.
\scterm{skill-skill} comparison must show both conditional rates and confirm that the exclusions no longer rule out the retained re-signing case.
An added 8\% branch would be ineffective if the case remained outside the stated scope.
She will then use same-case \scterm{replay-replay} comparison to check the calculation and source replay across the group to look for regressions.
Because the original replay already passed, another correct answer alone would not resolve the missing-condition concern.
Elena ends this review with a seven-member scope and an explicit conditional refinement request, while withholding commitment pending these checks.
The parent version and recorded revision intent remain available for the next review cycle.

\section{User Study}
\label{sec:user-study}

To evaluate how \tool supports skill review and refinement, we conducted a within-subjects study with 14 participants, comparing \tool with a \scterm{text-review} baseline.
We examined two research questions:
\begin{itemize}
    \item \textbf{RQ1 (\scterm{rq1})}: How does \tool help reviewers identify consolidation issues and substantiate their judgments with source and execution evidence?
    \item \textbf{RQ2 (\scterm{rq2})}: How does \tool support expressing revision intent and checking whether a candidate implements the intended change?
\end{itemize}

\subsection{Study Method}

\subsubsection{Participants}
\label{sec:study-participants}
We recruited 14 participants (P1--P14; 9 men, 5 women), aged 19--32, through social media and word of mouth.
They have 1-5 years of agent project experience ($M=2.93$, $SD=1.49$); nine have computing or engineering backgrounds, four business or finance, and one design.
\autoref{tab:study-demographics} summarizes their demographics.

\begin{table}[t]
  \centering
  \caption{Demographics and prior agent-project experience of the 14 participants. Agent projects counts projects they worked on before the study. Participant IDs (P1--P14) link these profiles to feedback in the study results.}
  \label{tab:study-demographics}
  \small
  \setlength{\tabcolsep}{3pt}
  \renewcommand{\arraystretch}{1.05}
  \begin{tabular}{@{}ccclc@{}}
    \toprule
    \textbf{ID} & \textbf{Gender} & \shortstack{\textbf{Age}\\\textbf{(years)}} & \textbf{Specialization} & \shortstack{\textbf{Agent}\\\textbf{Projects}} \\
    \midrule
    P1 & Male & 27 & Finance & 4 \\
    P2 & Male & 29 & Computing & 3 \\
    P3 & Male & 32 & Engineering & 3 \\
    P4 & Female & 24 & Finance & 2 \\
    P5 & Male & 32 & Computing & 5 \\
    P6 & Female & 27 & Design & 2 \\
    P7 & Female & 28 & Business & 2 \\
    P8 & Female & 22 & Computing & 3 \\
    P9 & Male & 22 & Computing & 4 \\
    P10 & Male & 25 & Computing & >5 \\
    P11 & Female & 19 & Engineering & 1 \\
    P12 & Male & 20 & Business & 2 \\
    P13 & Male & 23 & Computing & 3 \\
    P14 & Male & 26 & Computing & >5 \\
    \bottomrule
  \end{tabular}
\end{table}

\subsubsection{Materials and Tasks}
\label{sec:study-conditions}
\label{sec:study-tasks}
Both conditions use the same domain rules, synthesis and replay capabilities, with matched review time and model-call allowances.
The \scterm{text-review} baseline omits \tool's structured evidence organization, system-provided comparisons, automatic diagnostic and action recommendations, and evidence-linked refinement guidance.
We compare the two conditions to examine the combined contribution of these supports.

Participants review parallel skill packets matched for size and issue types.
Packets include questionable membership, missing or overgeneralized constraints, execution failures, and supported cases that need no change.
In both conditions, participants complete the same two tasks.
In \textit{Task 1 (RQ1)}, they inspect skill content, source-patch membership, and case-level replay results to identify a consolidation issue and record a judgment with supporting evidence.
In \textit{Task 2 (RQ2)}, they revise the skill content or membership, specify their revision intent and what should remain unchanged, and inspect the resulting version and its replay outcomes.
They can revise again, accept the version, or defer commitment; we retain their final skill libraries for the technical evaluation in \autoref{sec:technical-evaluation}.

\subsubsection{Procedure}
\label{sec:study-procedure}
Remote Zoom sessions begin with a 5-minute introduction to the domain rules and a 10-minute tutorial with a separate practice case.
Participants then spend 25 minutes on Tasks 1 and 2 in each condition, with condition order and packet assignment counterbalanced.
A 10-minute questionnaire follows each condition.
A final 15-minute semi-structured interview revisits participants' decisions and difficulties.

\subsubsection{Measures and Analysis}
\label{sec:study-measures}
For RQ1 and RQ2, participants rate the same 12 statements after each condition on 7-point agreement scales (1 = strongly disagree; 7 = strongly agree).
We summarize each item using its response distribution, mean, sample SD, and number of agreement ratings (5--7).
We compare the 14 paired responses using exact two-sided Wilcoxon signed-rank tests~\cite{wilcoxon1945individual}, with Holm correction across the 12 items ($\alpha=.05$)~\cite{holm1979simple}, and report paired rank-biserial correlations as effect sizes.
Positive effects favor \tool, except for \scterm{q9} (Q9), where lower ratings are preferable.
We also apply thematic analysis to the interviews~\cite{braun2006using} to contextualize participants' decisions and difficulties.

\subsection{Results}
\label{sec:study-results}

\begin{figure*}[t]
    \centering
    \includegraphics[width=\textwidth]{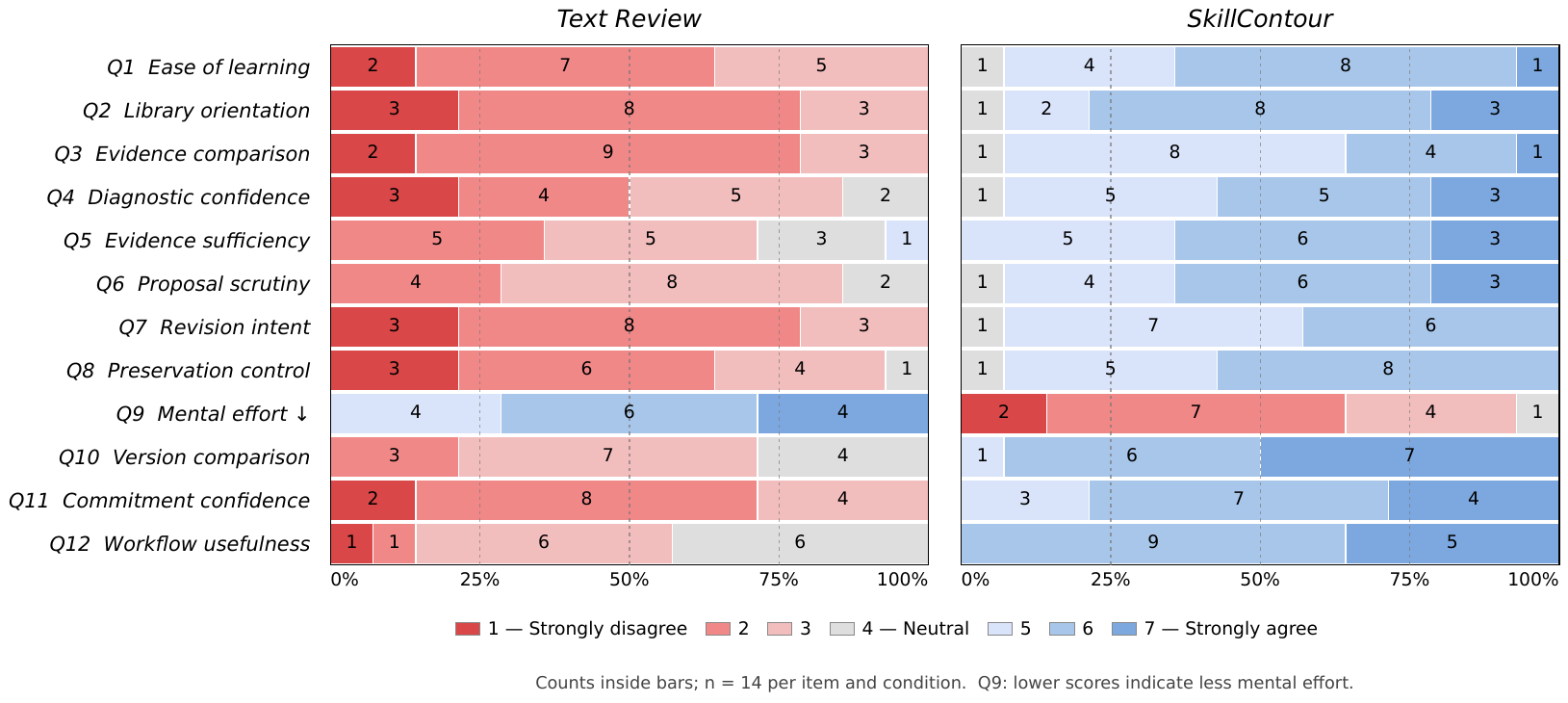}
    \caption{Seven-point questionnaire response distributions for \scterm{text-review} and \scterm{system}. Each item has 14 valid responses per condition; segment labels indicate response counts. Colors encode agreement from 1 (strongly disagree) to 7 (strongly agree). Q9 measures mental effort, for which lower scores indicate less effort; higher scores on the other items indicate a more positive experience.}
    \Description{Two panels show seven-color stacked bars for 12 questionnaire items. \scname{system} receives predominantly ratings of five to seven on the eleven positive-experience items and one to four on mental effort. \scname{text-review} receives predominantly ratings of one to four on positive-experience items and five to seven on mental effort.}
    \label{fig:user-study-ratings}
\end{figure*}

Participants rated \tool more favorably than \scterm{text-review} across all 12 items, including lower mental effort (Q9).
All paired comparisons remained significant after Holm correction (adjusted $p=.0015$ for each item).
\autoref{tab:user-study-paired-ratings} reports means, SDs, and paired tests for the 14 participants; \autoref{fig:user-study-ratings} shows response distributions.
The accounts below describe how participants related these ratings to their review experience.

\begin{table*}[t]
    \centering
    \small
    \caption{Subjective ratings and paired comparisons for \scterm{text-review} and \scterm{system} (7-point scales; $N=14$). Values are mean (sample SD).}
    \label{tab:user-study-paired-ratings}
    \begin{tabular*}{\textwidth}{@{\extracolsep{\fill}}lccrrr@{}}
        \toprule
        \textbf{Item} & \shortstack{\scterm{text-review}\\(Baseline)} & \scterm{system} & $W$ & $p_{\mathrm{Holm}}$ & $r_{\mathrm{rb}}$ \\
        \midrule
        \multicolumn{6}{@{}l}{\textit{RQ1: \scterm{rq1}}} \\
        Q1: \scterm{q1}$\uparrow$ & 2.21 (0.70) & 5.64 (0.74) & 0 & 0.0015 & $+1.00$ \\
        Q2: \scterm{q2}$\uparrow$ & 2.00 (0.68) & 5.93 (0.83) & 0 & 0.0015 & $+1.00$ \\
        Q3: \scterm{q3}$\uparrow$ & 2.07 (0.62) & 5.36 (0.74) & 0 & 0.0015 & $+1.00$ \\
        Q4: \scterm{q4}$\uparrow$ & 2.43 (1.02) & 5.71 (0.91) & 0 & 0.0015 & $+1.00$ \\
        Q5: \scterm{q5}$\uparrow$ & 3.00 (0.96) & 5.86 (0.77) & 0 & 0.0015 & $+1.00$ \\
        \midrule
        \multicolumn{6}{@{}l}{\textit{RQ2: \scterm{rq2}}} \\
        Q6: \scterm{q6}$\uparrow$ & 2.86 (0.66) & 5.79 (0.89) & 0 & 0.0015 & $+1.00$ \\
        Q7: \scterm{revision-intent}$\uparrow$ & 2.00 (0.68) & 5.36 (0.63) & 0 & 0.0015 & $+1.00$ \\
        Q8: \scterm{q8}$\uparrow$ & 2.21 (0.89) & 5.50 (0.65) & 0 & 0.0015 & $+1.00$ \\
        Q9: \scterm{q9}$\downarrow$ & 6.00 (0.78) & 2.29 (0.83) & 0 & 0.0015 & $-1.00$ \\
        Q10: \scterm{q10}$\uparrow$ & 3.07 (0.73) & 6.43 (0.65) & 0 & 0.0015 & $+1.00$ \\
        Q11: \scterm{q11}$\uparrow$ & 2.14 (0.66) & 6.07 (0.73) & 0 & 0.0015 & $+1.00$ \\
        Q12: \scterm{q12}$\uparrow$ & 3.21 (0.89) & 6.36 (0.50) & 0 & 0.0015 & $+1.00$ \\
        \bottomrule
    \end{tabular*}
    \par\smallskip
    \begin{minipage}{\textwidth}
        \footnotesize
        $W$ is the smaller signed-rank sum in the exact two-sided paired Wilcoxon test;
        $p_{\mathrm{Holm}}$ is corrected across all 12 items.
        $r_{\mathrm{rb}}$ is the paired rank-biserial correlation for \scterm{system} minus \scterm{text-review}.
        Higher ratings are preferable except for Q9 (mental effort).
        Every participant's difference has the same direction within each item, giving $W=0$ and $|r_{\mathrm{rb}}|=1$ throughout.
    \end{minipage}
\end{table*}

\subsubsection{RQ1: \scterm{rq1}}
\label{sec:study-results-rq1}

\paragraph{Locating Issues and Connecting Evidence.}
Participants rated \tool more favorably for identifying review targets (Q2: $M=5.93$, $SD=0.83$) than \scterm{text-review} ($M=2.00$, $SD=0.68$), with evidence comparison (Q3) showing the same pattern.
P3 described using the \scterm{skill-list} to prioritize review, while P8 valued the \scterm{version-matrix} for \textit{``an overall view of where problems might be.''}
For closer inspection, P5 selected skills, patches, and replay traces to compare: \textit{``\ldots{} The structured comparison helps me quickly find the content and evidence I need to decide what to do next.''}

\paragraph{Confidence and Grounds for a Decision.}
Diagnostic confidence was higher with \tool (Q4: $M=5.71$, $SD=0.91$) than \scterm{text-review} ($M=2.43$, $SD=1.02$), alongside more favorable ratings for evidence sufficiency (Q5).
P4 and P6 described difficulty interpreting domain rules and connecting discrepancies to replay evidence with \scterm{text-review}.
Even after noticing a mismatch between a skill and its sources, they remained uncertain whether execution supported their interpretation.
P4 linked greater confidence to the highlighted comparisons: \textit{``\ldots{} Here, the key points in the skill, patch, and replay are already highlighted, so I have more confidence in the diagnosis.''}
For ease of learning (Q1), P10 similarly contrasted the clear interaction steps with the effort of working through model calls, explanations, and replay records in the baseline.

\subsubsection{RQ2: \scterm{rq2}}
\label{sec:study-results-rq2}
\paragraph{Expressing Intent and Preserving Constraints.}
Participants rated \tool more favorably for expressing revision intent (Q7: $M=5.36$, $SD=0.63$) than \scterm{text-review} ($M=2.00$, $SD=0.68$).
Ratings for scrutinizing proposed changes (Q6) and specifying what to preserve (Q8) followed the same pattern.
The comparisons helped participants move from an identified discrepancy to a specific revision request.
One participant explained how the four comparison dimensions clarified their request: \textit{``\ldots{} After looking at the comparisons, I could make my request more specific\ldots{}''}
P12 emphasized preservation: \textit{``When fixing a problem, I worry that regenerating the skill will also affect parts that were already correct. Being able to specify which parts to preserve gives me more confidence in the revised skill.''}
These accounts reflect perceived control over both the requested change and its limits.

\paragraph{Comparing Versions and Deciding to Commit.}
Version comparison received higher ratings with \tool (Q10: $M=6.43$, $SD=0.65$) than \scterm{text-review} ($M=3.07$, $SD=0.73$), as did commitment confidence (Q11).
P6 noted that a plausible-looking revision could still require considerable effort to inspect.
Comparing before-and-after replay outcomes and compatibility assessments reduced the need for line-by-line review and helped them judge \textit{``whether the skill is getting better or moving in the wrong direction.''}
This feedback links confidence in commitment to inspecting a revision's consequences.

\paragraph{Effort and Overall Usefulness.}
Participants reported lower mental effort with \tool (Q9: $M=2.29$, $SD=0.83$) than \scterm{text-review} ($M=6.00$, $SD=0.78$), together with greater workflow usefulness (Q12).
P3 described spending less effort remembering changes and searching through records.
P14 emphasized the connected workflow: \textit{``After changing a skill, I can go straight to the replay results and then to the evidence to see whether I trust them. When there is a lot of evidence, the highlights, comparisons, and summaries help me work through it.''}
\autoref{sec:technical-evaluation} examines deployment outcomes for the resulting libraries on held-out tasks.

\section{Technical Evaluation}
\label{sec:technical-evaluation}

We conducted a technical evaluation to assess whether reviewing skills with \tool improves agent performance on unseen tasks.
Using the final libraries produced in the user study, we compared deployment performance across four conditions: \scterm{no-skill}, \scterm{automatic}, \scterm{text-reviewed}, and \scterm{system-reviewed}.

\subsection{Data Collection}
\label{sec:technical-setup}

We used NBA contract reasoning tasks from RuleArena~\cite{zhou-etal-2025-rulearena}, with initial libraries consolidated from source-validated patches (\autoref{sec:framework-loop}).
Each skill was reviewed alongside its member patches, source tasks, and replay records.
The 14 participants in the user study (\autoref{sec:user-study}) each contributed a final library under \scterm{text-review} and \tool, yielding 28 libraries with associated revision records.
Task packets were counterbalanced across conditions.
Each library incorporated only approved updates; unchanged libraries were also retained.
All libraries were fixed before deployment and evaluated independently on the same 45 valid NBA test tasks.
These tasks were separate from the construction and review sources, and participants could not access them or their reference answers during review.

\subsection{Metrics: Task Correctness and Regressions}
\label{sec:technical-measures}

\scterm{accuracy} is the percentage of the 45 held-out tasks accepted by the native verifier, requiring the complete decision, including the illegal operation and responsible team when applicable.
We report gains over \scterm{automatic} in percentage points.
To distinguish benefits from regressions, \scterm{helped} and \scterm{hurt} count incorrect-to-correct and correct-to-incorrect transitions relative to \scterm{no-skill}, respectively.
Metrics are computed per library and summarized as means and sample SDs across the 14 libraries per reviewed condition, with each participant weighted equally.

\subsection{Experiment Setups and Results}
\label{sec:technical-results}

We used DeepSeek-V4-Flash~\cite{deepseekai2026v4} with fixed prompts, retrieval policy, context budget, and decoding settings across conditions, evaluating each reviewed library once.

\scterm{automatic} achieved 44.44\% accuracy, compared with 28.89\% for \scterm{no-skill} (\autoref{tab:technical-evaluation}).
Both reviewed conditions achieved higher mean accuracy, with a larger gain under \tool.
\scterm{text-reviewed} reached 49.21\% mean accuracy ($SD=5.50$), a gain of 4.76 percentage points over \scterm{automatic}, whereas \scterm{system-reviewed} reached 72.70\% ($SD=7.87$), a gain of 28.25 points.

\begin{figure*}[t]
    \centering
    \includegraphics[width=\textwidth]{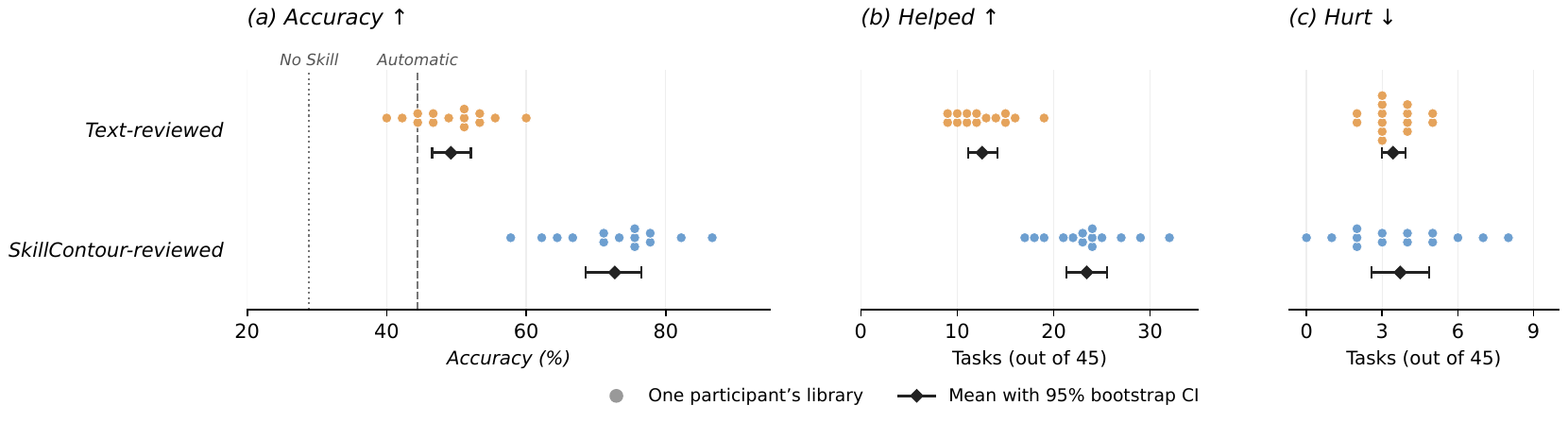}
    \caption{Deployment outcomes for the 14 participant-approved libraries in each review condition on the same 45 NBA tasks. Each colored point represents one library; vertical offsets separate points with identical values. Black diamonds and whiskers show means and 95\% percentile bootstrap confidence intervals from 50,000 participant resamples. These intervals describe variation across libraries on the fixed test set, not variation across test sets or repeated executor runs. Reference lines in (a) mark the shared \scterm{no-skill} and \scterm{automatic} accuracies. \scterm{helped} and \scterm{hurt} count transitions relative to \scterm{no-skill}.}
    \Description{Three panels compare \scname{text-reviewed} and \scname{system-reviewed} libraries. \scname{system-reviewed} has higher mean accuracy and more helped tasks. Its hurt count is slightly higher on average and more dispersed.}
    \label{fig:technical-evaluation-results}
\end{figure*}

The advantage of \scterm{system-reviewed} also held within participants.
All 14 libraries outperformed both their \scterm{text-reviewed} counterparts and \scterm{automatic} (\autoref{fig:technical-evaluation-results}).
The mean paired gain over \scterm{text-reviewed} was 23.49 percentage points (95\% participant-bootstrap CI: [20.16, 27.14]).
The interval describes variation across participant libraries on the fixed test set; it does not estimate variability across repeated executor runs or other task sets.

The transition counts show that the accuracy advantage came with more corrected failures, while regressions persisted.
\scterm{system-reviewed} corrected a mean of 23.43 \scterm{no-skill} failures, compared with 12.57 for \scterm{text-reviewed} and 10 for \scterm{automatic}.
Its mean \scterm{hurt} count was slightly higher: 3.71, compared with 3.43 and 3, respectively.
Regressions also varied more across \scterm{system-reviewed} libraries ($SD=2.30$) than \scterm{text-reviewed} libraries ($SD=0.94$).
These results support the usefulness of the reviewed libraries on unseen NBA tasks, but do not indicate improved regression control.
Inspecting both corrected failures and newly introduced errors remains necessary when assessing a library for deployment.

\begin{table*}[t]
    \centering
    \small
    \caption{Deployment performance on the 45 valid NBA test tasks with
    DeepSeek-V4-Flash. \scterm{correct} denotes strictly correct tasks. \scterm{helped} and \scterm{hurt}
    count incorrect-to-correct and correct-to-incorrect transitions relative to
    \scterm{no-skill}. Reviewed conditions report mean (sample SD) across 14 participant
    libraries. $\Delta$ \scterm{accuracy} is the mean difference from \scterm{automatic}
    in percentage points (pp).}
    \label{tab:technical-evaluation}
    \begin{tabular*}{\textwidth}{@{\extracolsep{\fill}}lccccc@{}}
        \toprule
        \textbf{Condition}
        & \shortstack{\scterm{correct}$\uparrow$\\(/45)}
        & \shortstack{\scterm{accuracy}$\uparrow$\\(\%)}
        & \shortstack{$\boldsymbol{\Delta}$ \scterm{accuracy}$\uparrow$\\(pp vs.\ \scterm{automatic})}
        & \shortstack{\scterm{helped}$\uparrow$\\(/45)}
        & \shortstack{\scterm{hurt}$\downarrow$\\(/45)} \\
        \midrule
        \scterm{no-skill}$^{\dagger}$ & 13 & 28.89 & --- & --- & --- \\
        \scterm{automatic} & 20 & 44.44 & --- & 10 & 3 \\
        \midrule
        \scterm{text-reviewed} & 22.14 (2.48) & 49.21 (5.50) & +4.76 & 12.57 (2.93) & 3.43 (0.94) \\
        \scterm{system-reviewed} & 32.71 (3.54) & 72.70 (7.87) & +28.25 & 23.43 (4.11) & 3.71 (2.30) \\
        \bottomrule
    \end{tabular*}
    \par\smallskip
    \begin{minipage}{\textwidth}
        \footnotesize
        \scterm{no-skill} and \scterm{automatic} are shared reference results and are not duplicated
        across participants. --- denotes inapplicable reference comparisons.
        $^{\dagger}$\scterm{no-skill} reuses the recorded single-run
        baseline, with no repeated-run variation estimate.
    \end{minipage}
\end{table*}

\section{Discussion}
\label{sec:discussion}

Drawing on our usage scenario, user study, and technical evaluation, we view skill consolidation as an iterative process in which reviewers assess evidence for reuse, specify what to change and preserve, and inspect candidate versions before commitment.
This perspective yields three design implications for interactive skill review.

\subsection{Design Implications}
\label{sec:design-implications}

\paragraph{Grounding Reuse Decisions in Source and Execution Evidence.}
Participants described structured comparisons as helping them connect skill content with relevant source and replay evidence (\autoref{sec:study-results-rq1}).
The usage scenario illustrates why these connections matter: a replay can reach the correct answer by applying a source-specific rule absent from the synthesized skill.
Review interfaces should therefore expose which sources justify a proposed scope and how observed execution relates to the prescribed procedure.
This lets reviewers distinguish a missing condition from an incompatible member or an execution deviation before deciding what to revise.
Source replay can then check whether a revision preserves behavior on reviewed cases, while evaluation on unseen tasks separately assesses its usefulness beyond those sources.

\paragraph{Separating Diagnostic Evidence from Revision Intent.}
Participants valued making revision requests more specific and stating what should remain unchanged; P12, for example, worried that regeneration could alter parts that were already correct (\autoref{sec:study-results-rq2}).
This suggests that review tools should make the intended change and its preservation constraints explicit before generation.
Diagnostic evidence identifies a concern, but leaves room for different responses: a scope mismatch might warrant removing a member or restoring a missing condition.
Keeping evidence selection separate from the requested operation allows reviewers to retain useful evidence while challenging the system's recommendation.
The resulting intent should remain available alongside the candidate version, so reviewers can check both whether the requested change appears and whether replay reveals unintended consequences.

\paragraph{Supporting Calibrated Scrutiny Before Commitment.}
Participants reported greater confidence in diagnosing issues and deciding whether to commit, but these perceptions do not establish the correctness of their judgments or appropriate reliance~\cite{lee2004trust}.
A related caution comes from Semantic Commit, whose participants sometimes overlooked unflagged material despite valuing transparency~\cite{vaithilingam2025semanticcommit}.
For skill review, this suggests keeping unflagged sources, contrary evidence, and unresolved checks accessible alongside highlighted concerns.
Progressive inspection should help reviewers move from a summary to the evidence needed for a decision, while editable recommendations and deferred commitment preserve room to disagree or seek further evidence.
The design aim is to make scrutiny manageable without treating a recommendation or a passing replay as sufficient grounds for acceptance.

\subsection{Generalizability}
\label{sec:generalizability}

The review loop may apply to other forms of reusable agent guidance when source experiences, candidate instructions, and subsequent behavior can be linked and inspected.
Its four comparison dimensions offer questions to adapt to a task: when guidance applies, what steps it prescribes, what effect it intends, and which exceptions limit reuse.
For a coding skill, for example, these could concern repository prerequisites, editing and testing steps, the intended program behavior, and unsupported configurations; source changes, execution logs, and tests would provide corresponding evidence.
Such adaptation requires domain-specific representations and outcome criteria, especially where feedback is subjective, incomplete, or expensive to obtain.
Our evaluation addresses NBA rule reasoning with explicit verifiers, so it does not establish effectiveness in these other settings.
The transferable proposal is a way to organize review decisions; the adequacy of its evidence and comparisons must be evaluated in each setting.

\subsection{Limitations and Future Work}
\label{sec:limitations}

Our evaluation involved 14 participants in short review sessions and deployment on 45 NBA tasks, leaving sustained use in a growing library untested.
The cohort had agent-project experience but was not a representative sample of specialist agent engineers.
Each reviewed library was evaluated once, so the results do not estimate repeated-run variability.
Larger and longitudinal studies could examine how review decisions change with domain expertise and familiarity, including whether users continue to inspect contrary evidence as their confidence grows.

Our comparison evaluates the integrated workflow, leaving the individual contributions of comparison dimensions, recommendations, and revision controls unresolved.
Component comparisons and budget-matched automatic refinement could clarify their contributions while accounting for human time and model usage.
Finally, the current all-source-pass commitment check limits review of partial-support candidates.
Future versions could support explicit acceptance of a narrower scope, with retained failures and reviewer rationale visible to subsequent users.

\section{Conclusion}
\label{sec:conclusion}

We presented \tool, a mixed-initiative framework and system for reviewing the consolidation of instance-level patches into reusable agent skills.
By connecting \scterm{scope}, \scterm{evidence}, and \scterm{commit}, the system lets reviewers trace a concern to its sources, specify a revision intent, and inspect the resulting version before approving a library update.
This approach frames skill evolution as a reviewable process in which automated proposals and replay outcomes inform, rather than replace, decisions about reuse.

\bibliographystyle{ACM-Reference-Format}
\bibliography{references}


\begin{thebibliography}{54}

%%% the Web address.

\ifx \showCODEN    \undefined \def \showCODEN     #1{\unskip}     \fi
\ifx \showISBNx    \undefined \def \showISBNx     #1{\unskip}     \fi
\ifx \showISBNxiii \undefined \def \showISBNxiii  #1{\unskip}     \fi
\ifx \showISSN     \undefined \def \showISSN      #1{\unskip}     \fi
\ifx \showLCCN     \undefined \def \showLCCN      #1{\unskip}     \fi
\ifx \shownote     \undefined \def \shownote      #1{#1}          \fi
\ifx \showarticletitle \undefined \def \showarticletitle #1{#1}   \fi
\ifx \showURL      \undefined \def \showURL       {\relax}        \fi
% invisible to TeX
\providecommand\bibfield[2]{#2}
\providecommand\bibinfo[2]{#2}
\providecommand\natexlab[1]{#1}
\providecommand\showeprint[2][]{arXiv:#2}

\bibitem[Arawjo et~al\mbox{.}(2023)]%
        {arawjo2023chainforge}
\bibfield{author}{\bibinfo{person}{Ian Arawjo}, \bibinfo{person}{Priyan
  Vaithilingam}, \bibinfo{person}{Martin Wattenberg}, {and}
  \bibinfo{person}{Elena~L. Glassman}.} \bibinfo{year}{2023}\natexlab{}.
\newblock \showarticletitle{{ChainForge}: An Open-Source Visual Programming
  Environment for Prompt Engineering}. In \bibinfo{booktitle}{\emph{Adjunct
  Proceedings of the 36th Annual ACM Symposium on User Interface Software and
  Technology}}. \bibinfo{publisher}{Association for Computing Machinery},
  Article \bibinfo{articleno}{4}, \bibinfo{numpages}{3}~pages.
\newblock
\href{https://doi.org/10.1145/3586182.3616660}{doi:\nolinkurl{10.1145/3586182.3616660}}


\bibitem[Braun and Clarke(2006)]%
        {braun2006using}
\bibfield{author}{\bibinfo{person}{Virginia Braun} {and}
  \bibinfo{person}{Victoria Clarke}.} \bibinfo{year}{2006}\natexlab{}.
\newblock \showarticletitle{Using thematic analysis in psychology}.
\newblock \bibinfo{journal}{\emph{Qualitative Research in Psychology}}
  \bibinfo{volume}{3}, \bibinfo{number}{2} (\bibinfo{year}{2006}),
  \bibinfo{pages}{77--101}.
\newblock
\href{https://doi.org/10.1191/1478088706qp063oa}{doi:\nolinkurl{10.1191/1478088706qp063oa}}


\bibitem[Chen et~al\mbox{.}(2026)]%
        {chen2026skillcat}
\bibfield{author}{\bibinfo{person}{Kunfeng Chen}, \bibinfo{person}{Qihuang
  Zhong}, \bibinfo{person}{Juhua Liu}, {and} \bibinfo{person}{Bo Du}.}
  \bibinfo{year}{2026}\natexlab{}.
\newblock \bibinfo{title}{{SkillCAT}: Contrastive, Assessment-Augmented and
  Topology-Aware Skill Self-Evolution for {LLM} Agents}.
\newblock
\href{https://doi.org/10.48550/ARXIV.2606.13317}{doi:\nolinkurl{10.48550/ARXIV.2606.13317}}


\bibitem[Dai et~al\mbox{.}(2026)]%
        {dai2026recmem}
\bibfield{author}{\bibinfo{person}{Zijie Dai}, \bibinfo{person}{Shiyuan Deng},
  \bibinfo{person}{Sheng Guan}, \bibinfo{person}{Yizhou Tian},
  \bibinfo{person}{Xin Yao}, \bibinfo{person}{Xiao Yan}, {and}
  \bibinfo{person}{James Cheng}.} \bibinfo{year}{2026}\natexlab{}.
\newblock \showarticletitle{{RecMem}: Recurrence-based Memory Consolidation for
  Efficient and Effective Long-Running {LLM} Agents}. In
  \bibinfo{booktitle}{\emph{Findings of the Association for Computational
  Linguistics: {ACL} 2026}}. \bibinfo{publisher}{Association for Computational
  Linguistics}, \bibinfo{pages}{32353--32376}.
\newblock
\href{https://doi.org/10.18653/v1/2026.findings-acl.1619}{doi:\nolinkurl{10.18653/v1/2026.findings-acl.1619}}


\bibitem[{DeepSeek-AI} et~al\mbox{.}(2026)]%
        {deepseekai2026v4}
\bibfield{author}{\bibinfo{person}{{DeepSeek-AI}} {et~al\mbox{.}}}
  \bibinfo{year}{2026}\natexlab{}.
\newblock \bibinfo{title}{{DeepSeek-V4}: Towards Highly Efficient Million-Token
  Context Intelligence}.
\newblock
\showeprint[arxiv]{2606.19348}~[cs.CL]
\href{https://doi.org/10.48550/arXiv.2606.19348}{doi:\nolinkurl{10.48550/arXiv.2606.19348}}


\bibitem[Desmond et~al\mbox{.}(2025)]%
        {desmond2025trajectoryexplorer}
\bibfield{author}{\bibinfo{person}{Michael Desmond}, \bibinfo{person}{Ja~Young
  Lee}, \bibinfo{person}{Ibrahim Ibrahim}, \bibinfo{person}{James~M. Johnson},
  \bibinfo{person}{Avirup Sil}, \bibinfo{person}{Justin MacNair}, {and}
  \bibinfo{person}{Ruchir Puri}.} \bibinfo{year}{2025}\natexlab{}.
\newblock \showarticletitle{Agent Trajectory Explorer: Visualizing and
  Providing Feedback on Agent Trajectories}. In
  \bibinfo{booktitle}{\emph{Proceedings of the AAAI Conference on Artificial
  Intelligence}}, Vol.~\bibinfo{volume}{39}. \bibinfo{pages}{29634--29636}.
\newblock
\href{https://doi.org/10.1609/aaai.v39i28.35350}{doi:\nolinkurl{10.1609/aaai.v39i28.35350}}


\bibitem[Endert(2014)]%
        {endert2014semantic}
\bibfield{author}{\bibinfo{person}{Alex Endert}.}
  \bibinfo{year}{2014}\natexlab{}.
\newblock \showarticletitle{Semantic Interaction for Visual Analytics: Toward
  Coupling Cognition and Computation}.
\newblock \bibinfo{journal}{\emph{IEEE Computer Graphics and Applications}}
  \bibinfo{volume}{34}, \bibinfo{number}{4} (\bibinfo{year}{2014}),
  \bibinfo{pages}{8--15}.
\newblock
\href{https://doi.org/10.1109/MCG.2014.73}{doi:\nolinkurl{10.1109/MCG.2014.73}}


\bibitem[Epperson et~al\mbox{.}(2025)]%
        {epperson2025agdebugger}
\bibfield{author}{\bibinfo{person}{Will Epperson}, \bibinfo{person}{Gagan
  Bansal}, \bibinfo{person}{Victor Dibia}, \bibinfo{person}{Adam Fourney},
  \bibinfo{person}{Jack Gerrits}, \bibinfo{person}{Erkang Zhu}, {and}
  \bibinfo{person}{Saleema Amershi}.} \bibinfo{year}{2025}\natexlab{}.
\newblock \showarticletitle{Interactive Debugging and Steering of Multi-Agent
  {AI} Systems}. In \bibinfo{booktitle}{\emph{Proceedings of the 2025 CHI
  Conference on Human Factors in Computing Systems}}.
  \bibinfo{publisher}{Association for Computing Machinery}.
\newblock
\href{https://doi.org/10.1145/3706598.3713581}{doi:\nolinkurl{10.1145/3706598.3713581}}


\bibitem[Fang et~al\mbox{.}(2025)]%
        {fang2025memp}
\bibfield{author}{\bibinfo{person}{Runnan Fang}, \bibinfo{person}{Yuan Liang},
  \bibinfo{person}{Xiaobin Wang}, \bibinfo{person}{Jialong Wu},
  \bibinfo{person}{Shuofei Qiao}, \bibinfo{person}{Pengjun Xie},
  \bibinfo{person}{Fei Huang}, \bibinfo{person}{Huajun Chen}, {and}
  \bibinfo{person}{Ningyu Zhang}.} \bibinfo{year}{2025}\natexlab{}.
\newblock \bibinfo{title}{{Memp}: Exploring Agent Procedural Memory}.
\newblock
\href{https://doi.org/10.48550/ARXIV.2508.06433}{doi:\nolinkurl{10.48550/ARXIV.2508.06433}}


\bibitem[Fikes and Nilsson(1971)]%
        {fikes1971strips}
\bibfield{author}{\bibinfo{person}{Richard~E. Fikes} {and}
  \bibinfo{person}{Nils~J. Nilsson}.} \bibinfo{year}{1971}\natexlab{}.
\newblock \showarticletitle{{STRIPS}: A new approach to the application of
  theorem proving to problem solving}.
\newblock \bibinfo{journal}{\emph{Artificial Intelligence}}
  \bibinfo{volume}{2}, \bibinfo{number}{3-4} (\bibinfo{date}{Dec.}
  \bibinfo{year}{1971}), \bibinfo{pages}{189--208}.
\newblock
\href{https://doi.org/10.1016/0004-3702(71)90010-5}{doi:\nolinkurl{10.1016/0004-3702(71)90010-5}}


\bibitem[Forouzandeh et~al\mbox{.}(2026)]%
        {forouzandeh2026macla}
\bibfield{author}{\bibinfo{person}{Saman Forouzandeh}, \bibinfo{person}{Wei
  Peng}, \bibinfo{person}{Parham Moradi}, \bibinfo{person}{Xinghuo Yu}, {and}
  \bibinfo{person}{Mahdi Jalili}.} \bibinfo{year}{2026}\natexlab{}.
\newblock \showarticletitle{Learning Hierarchical Procedural Memory for {LLM}
  Agents through Bayesian Selection and Contrastive Refinement}. In
  \bibinfo{booktitle}{\emph{Proceedings of the 25th International Conference on
  Autonomous Agents and Multiagent Systems}} \emph{(\bibinfo{series}{AAMAS})}.
  \bibinfo{publisher}{International Foundation for Autonomous Agents and
  Multiagent Systems}, \bibinfo{pages}{1820--1828}.
\newblock
\href{https://doi.org/10.65109/fkyo8341}{doi:\nolinkurl{10.65109/fkyo8341}}


\bibitem[Gentner(1983)]%
        {gentner1983structure}
\bibfield{author}{\bibinfo{person}{Dedre Gentner}.}
  \bibinfo{year}{1983}\natexlab{}.
\newblock \showarticletitle{Structure-Mapping: A Theoretical Framework for
  Analogy}.
\newblock \bibinfo{journal}{\emph{Cognitive Science}} \bibinfo{volume}{7},
  \bibinfo{number}{2} (\bibinfo{date}{April} \bibinfo{year}{1983}),
  \bibinfo{pages}{155--170}.
\newblock
\href{https://doi.org/10.1207/s15516709cog0702_3}{doi:\nolinkurl{10.1207/s15516709cog0702_3}}


\bibitem[He and Yang(2026)]%
        {he2026skillcommit}
\bibfield{author}{\bibinfo{person}{Yu He} {and} \bibinfo{person}{Weikai Yang}.}
  \bibinfo{year}{2026}\natexlab{}.
\newblock \bibinfo{title}{{SkillCommit}: Evolving Agent Skills through
  Behaviorally Validated Scope Expansion}.
\newblock
\href{https://doi.org/10.48550/ARXIV.2608.15165}{doi:\nolinkurl{10.48550/ARXIV.2608.15165}}


\bibitem[Holm(1979)]%
        {holm1979simple}
\bibfield{author}{\bibinfo{person}{Sture Holm}.}
  \bibinfo{year}{1979}\natexlab{}.
\newblock \showarticletitle{A Simple Sequentially Rejective Multiple Test
  Procedure}.
\newblock \bibinfo{journal}{\emph{Scandinavian Journal of Statistics}}
  \bibinfo{volume}{6}, \bibinfo{number}{2} (\bibinfo{year}{1979}),
  \bibinfo{pages}{65--70}.
\newblock
\urldef\tempurl%
\url{https://www.jstor.org/stable/4615733}
\showURL{%
\tempurl}


\bibitem[Horvitz(1999)]%
        {horvitz1999mixedinitiative}
\bibfield{author}{\bibinfo{person}{Eric Horvitz}.}
  \bibinfo{year}{1999}\natexlab{}.
\newblock \showarticletitle{Principles of Mixed-Initiative User Interfaces}. In
  \bibinfo{booktitle}{\emph{Proceedings of the SIGCHI Conference on Human
  Factors in Computing Systems}}. \bibinfo{publisher}{Association for Computing
  Machinery}, \bibinfo{pages}{159--166}.
\newblock
\href{https://doi.org/10.1145/302979.303030}{doi:\nolinkurl{10.1145/302979.303030}}


\bibitem[Huang et~al\mbox{.}(2023)]%
        {huang2023memorysandbox}
\bibfield{author}{\bibinfo{person}{Ziheng Huang}, \bibinfo{person}{Sebastian
  Gutierrez}, \bibinfo{person}{Hemanth Kamana}, {and} \bibinfo{person}{Stephen
  MacNeil}.} \bibinfo{year}{2023}\natexlab{}.
\newblock \showarticletitle{Memory Sandbox: Transparent and Interactive Memory
  Management for Conversational Agents}. In \bibinfo{booktitle}{\emph{Adjunct
  Proceedings of the 36th Annual ACM Symposium on User Interface Software and
  Technology}}. \bibinfo{publisher}{Association for Computing Machinery}.
\newblock
\href{https://doi.org/10.1145/3586182.3615796}{doi:\nolinkurl{10.1145/3586182.3615796}}


\bibitem[Hutter and Pradel(2026)]%
        {hutter2026agentstepper}
\bibfield{author}{\bibinfo{person}{Robert Hutter} {and}
  \bibinfo{person}{Michael Pradel}.} \bibinfo{year}{2026}\natexlab{}.
\newblock \bibinfo{title}{{AgentStepper}: Interactive Debugging of Software
  Development Agents}.
\newblock
\href{https://doi.org/10.48550/ARXIV.2602.06593}{doi:\nolinkurl{10.48550/ARXIV.2602.06593}}


\bibitem[Jiang et~al\mbox{.}(2026)]%
        {jiang2026recallbot}
\bibfield{author}{\bibinfo{person}{Zhaojun Jiang}, \bibinfo{person}{Chunyuan
  Zheng}, \bibinfo{person}{Hongyi Chen}, {and} \bibinfo{person}{Liuqing Chen}.}
  \bibinfo{year}{2026}\natexlab{}.
\newblock \showarticletitle{{RECALLbot}: Designing Agentic Memory and
  Reciprocal Disclosure for Human--Chatbot Relationships}. In
  \bibinfo{booktitle}{\emph{Proceedings of the 2026 CHI Conference on Human
  Factors in Computing Systems}}. \bibinfo{publisher}{Association for Computing
  Machinery}, Article \bibinfo{articleno}{795}, \bibinfo{numpages}{20}~pages.
\newblock
\href{https://doi.org/10.1145/3772318.3790714}{doi:\nolinkurl{10.1145/3772318.3790714}}


\bibitem[Jones et~al\mbox{.}(2025)]%
        {jones2025memoryexpectations}
\bibfield{author}{\bibinfo{person}{Brennan Jones}, \bibinfo{person}{Kelsey
  Stemmler}, \bibinfo{person}{Emily Su}, \bibinfo{person}{Young-Ho Kim}, {and}
  \bibinfo{person}{Anastasia Kuzminykh}.} \bibinfo{year}{2025}\natexlab{}.
\newblock \showarticletitle{Users' Expectations and Practices with Agent
  Memory}. In \bibinfo{booktitle}{\emph{Extended Abstracts of the CHI
  Conference on Human Factors in Computing Systems}}.
  \bibinfo{publisher}{Association for Computing Machinery}, Article
  \bibinfo{articleno}{563}, \bibinfo{numpages}{8}~pages.
\newblock
\href{https://doi.org/10.1145/3706599.3720158}{doi:\nolinkurl{10.1145/3706599.3720158}}


\bibitem[Kirsh(2010)]%
        {kirsh2010external}
\bibfield{author}{\bibinfo{person}{David Kirsh}.}
  \bibinfo{year}{2010}\natexlab{}.
\newblock \showarticletitle{Thinking with External Representations}.
\newblock \bibinfo{journal}{\emph{AI \& Society}} \bibinfo{volume}{25},
  \bibinfo{number}{4} (\bibinfo{year}{2010}), \bibinfo{pages}{441--454}.
\newblock
\href{https://doi.org/10.1007/s00146-010-0272-8}{doi:\nolinkurl{10.1007/s00146-010-0272-8}}


\bibitem[Klein et~al\mbox{.}(2007)]%
        {klein2007dataframe}
\bibfield{author}{\bibinfo{person}{Gary Klein}, \bibinfo{person}{Jennifer~K.
  Phillips}, \bibinfo{person}{Erica~L. Rall}, {and} \bibinfo{person}{Deborah~A.
  Peluso}.} \bibinfo{year}{2007}\natexlab{}.
\newblock \showarticletitle{A Data--Frame Theory of Sensemaking}.
\newblock In \bibinfo{booktitle}{\emph{Expertise Out of Context: Proceedings of
  the Sixth International Conference on Naturalistic Decision Making}},
  \bibfield{editor}{\bibinfo{person}{Robert~R. Hoffman}} (Ed.).
  \bibinfo{publisher}{Lawrence Erlbaum Associates}, \bibinfo{address}{New York,
  NY, USA}, \bibinfo{pages}{113--155}.
\newblock


\bibitem[Lee and See(2004)]%
        {lee2004trust}
\bibfield{author}{\bibinfo{person}{John~D. Lee} {and}
  \bibinfo{person}{Katrina~A. See}.} \bibinfo{year}{2004}\natexlab{}.
\newblock \showarticletitle{Trust in Automation: Designing for Appropriate
  Reliance}.
\newblock \bibinfo{journal}{\emph{Human Factors}} \bibinfo{volume}{46},
  \bibinfo{number}{1} (\bibinfo{year}{2004}), \bibinfo{pages}{50--80}.
\newblock
\href{https://doi.org/10.1518/hfes.46.1.50_30392}{doi:\nolinkurl{10.1518/hfes.46.1.50_30392}}


\bibitem[Liu et~al\mbox{.}(2023)]%
        {liu2023geval}
\bibfield{author}{\bibinfo{person}{Yang Liu}, \bibinfo{person}{Dan Iter},
  \bibinfo{person}{Yichong Xu}, \bibinfo{person}{Shuohang Wang},
  \bibinfo{person}{Ruochen Xu}, {and} \bibinfo{person}{Chenguang Zhu}.}
  \bibinfo{year}{2023}\natexlab{}.
\newblock \showarticletitle{{G}-Eval: {NLG} Evaluation using Gpt-4 with Better
  Human Alignment}. In \bibinfo{booktitle}{\emph{Proceedings of the 2023
  Conference on Empirical Methods in Natural Language Processing}},
  \bibfield{editor}{\bibinfo{person}{Houda Bouamor}, \bibinfo{person}{Juan
  Pino}, {and} \bibinfo{person}{Kalika Bali}} (Eds.).
  \bibinfo{publisher}{Association for Computational Linguistics},
  \bibinfo{address}{Singapore}, \bibinfo{pages}{2511--2522}.
\newblock
\href{https://doi.org/10.18653/v1/2023.emnlp-main.153}{doi:\nolinkurl{10.18653/v1/2023.emnlp-main.153}}


\bibitem[Liu et~al\mbox{.}(2026)]%
        {liu2026skillrevise}
\bibfield{author}{\bibinfo{person}{Yuxuan Liu}, \bibinfo{person}{Zhaochen Su},
  \bibinfo{person}{Lingyun Xie}, \bibinfo{person}{Yuhao Zhang},
  \bibinfo{person}{Qing Zong}, \bibinfo{person}{Jiahe Guo},
  \bibinfo{person}{Zhongwei Xie}, \bibinfo{person}{Yiyan Ji},
  \bibinfo{person}{Yauwai Yim}, \bibinfo{person}{Hongyu Luo},
  \bibinfo{person}{Xiyu Ren}, \bibinfo{person}{Ruan Chenyu},
  \bibinfo{person}{Haoran Li}, {and} \bibinfo{person}{Yangqiu Song}.}
  \bibinfo{year}{2026}\natexlab{}.
\newblock \bibinfo{title}{{SkillRevise}: Improving {LLM}-Authored Agent Skills
  via Trace-Conditioned Skill Revision}.
\newblock
\href{https://doi.org/10.48550/arXiv.2606.01139}{doi:\nolinkurl{10.48550/arXiv.2606.01139}}


\bibitem[Lu et~al\mbox{.}(2025)]%
        {lu2025agentlens}
\bibfield{author}{\bibinfo{person}{Jiaying Lu}, \bibinfo{person}{Bo Pan},
  \bibinfo{person}{Jieyi Chen}, \bibinfo{person}{Yingchaojie Feng},
  \bibinfo{person}{Jingyuan Hu}, \bibinfo{person}{Yuchen Peng}, {and}
  \bibinfo{person}{Wei Chen}.} \bibinfo{year}{2025}\natexlab{}.
\newblock \showarticletitle{{AgentLens}: Visual Analysis for Agent Behaviors in
  {LLM}-Based Autonomous Systems}.
\newblock \bibinfo{journal}{\emph{IEEE Transactions on Visualization and
  Computer Graphics}} \bibinfo{volume}{31}, \bibinfo{number}{8}
  (\bibinfo{date}{Aug.} \bibinfo{year}{2025}), \bibinfo{pages}{4182--4197}.
\newblock
\showISSN{2160-9306}
\href{https://doi.org/10.1109/TVCG.2024.3394053}{doi:\nolinkurl{10.1109/TVCG.2024.3394053}}


\bibitem[Lu et~al\mbox{.}(2026)]%
        {lu2026contractskill}
\bibfield{author}{\bibinfo{person}{Zijian Lu}, \bibinfo{person}{Yiping Zuo},
  \bibinfo{person}{Yupeng Nie}, \bibinfo{person}{Xin He},
  \bibinfo{person}{Weibei Fan}, \bibinfo{person}{Lianyong Qi}, {and}
  \bibinfo{person}{Shi Jin}.} \bibinfo{year}{2026}\natexlab{}.
\newblock \bibinfo{title}{{ContractSkill}: Repairable Contract-Based Skills for
  Multimodal Web Agents}.
\newblock
\href{https://doi.org/10.48550/arXiv.2603.20340}{doi:\nolinkurl{10.48550/arXiv.2603.20340}}


\bibitem[Ma et~al\mbox{.}(2026)]%
        {ma2026skillgen}
\bibfield{author}{\bibinfo{person}{Yuchen Ma}, \bibinfo{person}{Yue Huang},
  \bibinfo{person}{Han Bao}, \bibinfo{person}{Haomin Zhuang},
  \bibinfo{person}{Swadheen Shukla}, \bibinfo{person}{Michel Galley},
  \bibinfo{person}{Xiangliang Zhang}, {and} \bibinfo{person}{Stefan
  Feuerriegel}.} \bibinfo{year}{2026}\natexlab{}.
\newblock \bibinfo{title}{{SkillGen}: Verified Inference-Time Agent Skill
  Synthesis}.
\newblock
\href{https://doi.org/10.48550/ARXIV.2605.10999}{doi:\nolinkurl{10.48550/ARXIV.2605.10999}}


\bibitem[Ni et~al\mbox{.}(2026)]%
        {ni2026trace2skill}
\bibfield{author}{\bibinfo{person}{Jingwei Ni}, \bibinfo{person}{Yihao Liu},
  \bibinfo{person}{Xinpeng Liu}, \bibinfo{person}{Yutao Sun},
  \bibinfo{person}{Mengyu Zhou}, \bibinfo{person}{Pengyu Cheng},
  \bibinfo{person}{Dexin Wang}, \bibinfo{person}{Erchao Zhao},
  \bibinfo{person}{Xiaoxi Jiang}, {and} \bibinfo{person}{Guanjun Jiang}.}
  \bibinfo{year}{2026}\natexlab{}.
\newblock \bibinfo{title}{{Trace2Skill}: Distill Trajectory-Local Lessons into
  Transferable Agent Skills}.
\newblock
\href{https://doi.org/10.48550/ARXIV.2603.25158}{doi:\nolinkurl{10.48550/ARXIV.2603.25158}}


\bibitem[{OpenAI}(2024)]%
        {openai2024embeddings}
\bibfield{author}{\bibinfo{person}{{OpenAI}}.} \bibinfo{year}{2024}\natexlab{}.
\newblock \bibinfo{title}{New embedding models and {API} updates}.
\newblock
\urldef\tempurl%
\url{https://openai.com/index/new-embedding-models-and-api-updates/}
\showURL{%
\tempurl}


\bibitem[Ou et~al\mbox{.}(2025)]%
        {ou2025agentdiagnose}
\bibfield{author}{\bibinfo{person}{Tianyue Ou}, \bibinfo{person}{Wanyao Guo},
  \bibinfo{person}{Apurva Gandhi}, \bibinfo{person}{Graham Neubig}, {and}
  \bibinfo{person}{Xiang Yue}.} \bibinfo{year}{2025}\natexlab{}.
\newblock \showarticletitle{{AgentDiagnose}: An Open Toolkit for Diagnosing
  {LLM} Agent Trajectories}. In \bibinfo{booktitle}{\emph{Proceedings of the
  2025 Conference on Empirical Methods in Natural Language Processing: System
  Demonstrations}}. \bibinfo{publisher}{Association for Computational
  Linguistics}, \bibinfo{pages}{207--215}.
\newblock
\href{https://doi.org/10.18653/v1/2025.emnlp-demos.15}{doi:\nolinkurl{10.18653/v1/2025.emnlp-demos.15}}


\bibitem[Ouyang et~al\mbox{.}(2026)]%
        {ouyang2026reasoningbank}
\bibfield{author}{\bibinfo{person}{Siru Ouyang}, \bibinfo{person}{Jun Yan},
  \bibinfo{person}{I-Hung Hsu}, \bibinfo{person}{Yanfei Chen},
  \bibinfo{person}{Ke Jiang}, \bibinfo{person}{Zifeng Wang},
  \bibinfo{person}{Rujun Han}, \bibinfo{person}{Long~T. Le},
  \bibinfo{person}{Samira Daruki}, \bibinfo{person}{Xiangru Tang},
  \bibinfo{person}{Vishy Tirumalashetty}, \bibinfo{person}{George Lee},
  \bibinfo{person}{Mahsan Rofouei}, \bibinfo{person}{Hangfei Lin},
  \bibinfo{person}{Jiawei Han}, \bibinfo{person}{Chen-Yu Lee}, {and}
  \bibinfo{person}{Tomas Pfister}.} \bibinfo{year}{2026}\natexlab{}.
\newblock \showarticletitle{{ReasoningBank}: Scaling Agent Self-Evolving with
  Reasoning Memory}. In \bibinfo{booktitle}{\emph{The Fourteenth International
  Conference on Learning Representations}}.
\newblock
\urldef\tempurl%
\url{https://openreview.net/forum?id=jL7fwchScm}
\showURL{%
\tempurl}


\bibitem[Pirolli and Card(2005)]%
        {pirolli2005sensemaking}
\bibfield{author}{\bibinfo{person}{Peter Pirolli} {and} \bibinfo{person}{Stuart
  Card}.} \bibinfo{year}{2005}\natexlab{}.
\newblock \showarticletitle{The Sensemaking Process and Leverage Points for
  Analyst Technology as Identified Through Cognitive Task Analysis}. In
  \bibinfo{booktitle}{\emph{Proceedings of the International Conference on
  Intelligence Analysis}}. \bibinfo{address}{McLean, VA, USA},
  \bibinfo{pages}{2--4}.
\newblock
\urldef\tempurl%
\url{https://analysis.mitre.org/proceedings/Final_Papers_Files/206_Camera_Ready_Paper.pdf}
\showURL{%
\tempurl}


\bibitem[Ragan et~al\mbox{.}(2016)]%
        {ragan2016provenance}
\bibfield{author}{\bibinfo{person}{Eric~D. Ragan}, \bibinfo{person}{Alex
  Endert}, \bibinfo{person}{Jibonananda Sanyal}, {and} \bibinfo{person}{Jian
  Chen}.} \bibinfo{year}{2016}\natexlab{}.
\newblock \showarticletitle{Characterizing Provenance in Visualization and Data
  Analysis: An Organizational Framework of Provenance Types and Purposes}.
\newblock \bibinfo{journal}{\emph{IEEE Transactions on Visualization and
  Computer Graphics}} \bibinfo{volume}{22}, \bibinfo{number}{1}
  (\bibinfo{year}{2016}), \bibinfo{pages}{31--40}.
\newblock
\href{https://doi.org/10.1109/TVCG.2015.2467551}{doi:\nolinkurl{10.1109/TVCG.2015.2467551}}


\bibitem[Russell et~al\mbox{.}(1993)]%
        {russell1993sensemaking}
\bibfield{author}{\bibinfo{person}{Daniel~M. Russell}, \bibinfo{person}{Mark~J.
  Stefik}, \bibinfo{person}{Peter Pirolli}, {and} \bibinfo{person}{Stuart~K.
  Card}.} \bibinfo{year}{1993}\natexlab{}.
\newblock \showarticletitle{The Cost Structure of Sensemaking}. In
  \bibinfo{booktitle}{\emph{Proceedings of the SIGCHI Conference on Human
  Factors in Computing Systems}}. \bibinfo{publisher}{Association for Computing
  Machinery}, \bibinfo{pages}{269--276}.
\newblock
\href{https://doi.org/10.1145/169059.169209}{doi:\nolinkurl{10.1145/169059.169209}}


\bibitem[Sheng et~al\mbox{.}(2026)]%
        {sheng2026dills}
\bibfield{author}{\bibinfo{person}{Rui Sheng}, \bibinfo{person}{Yukun Yang},
  \bibinfo{person}{Chuhan Shi}, \bibinfo{person}{Yanna Lin},
  \bibinfo{person}{Zixin Chen}, \bibinfo{person}{Huamin Qu}, {and}
  \bibinfo{person}{Furui Cheng}.} \bibinfo{year}{2026}\natexlab{}.
\newblock \showarticletitle{{DiLLS}: Interactive Diagnosis of {LLM}-based
  Multi-agent Systems via Layered Summary of Agent Behaviors}. In
  \bibinfo{booktitle}{\emph{Proceedings of the 2026 {CHI} Conference on Human
  Factors in Computing Systems}} \emph{(\bibinfo{series}{{CHI} '26})}.
  \bibinfo{publisher}{ACM}, \bibinfo{pages}{1--17}.
\newblock
\href{https://doi.org/10.1145/3772318.3790815}{doi:\nolinkurl{10.1145/3772318.3790815}}


\bibitem[Shinn et~al\mbox{.}(2023)]%
        {shinn2023reflexion}
\bibfield{author}{\bibinfo{person}{Noah Shinn}, \bibinfo{person}{Federico
  Cassano}, \bibinfo{person}{Ashwin Gopinath}, \bibinfo{person}{Karthik
  Narasimhan}, {and} \bibinfo{person}{Shunyu Yao}.}
  \bibinfo{year}{2023}\natexlab{}.
\newblock \showarticletitle{Reflexion: Language Agents with Verbal
  Reinforcement Learning}. In \bibinfo{booktitle}{\emph{Advances in Neural
  Information Processing Systems}}, Vol.~\bibinfo{volume}{36}.
  \bibinfo{publisher}{Curran Associates, Inc.}
\newblock
\href{https://doi.org/10.52202/075280-0377}{doi:\nolinkurl{10.52202/075280-0377}}


\bibitem[Shneiderman(1996)]%
        {shneiderman1996eyes}
\bibfield{author}{\bibinfo{person}{Ben Shneiderman}.}
  \bibinfo{year}{1996}\natexlab{}.
\newblock \showarticletitle{The Eyes Have It: A Task by Data Type Taxonomy for
  Information Visualizations}. In \bibinfo{booktitle}{\emph{Proceedings of the
  1996 IEEE Symposium on Visual Languages}}. \bibinfo{publisher}{IEEE Computer
  Society Press}, \bibinfo{pages}{336--343}.
\newblock
\href{https://doi.org/10.1109/VL.1996.545307}{doi:\nolinkurl{10.1109/VL.1996.545307}}


\bibitem[Vaithilingam et~al\mbox{.}(2025)]%
        {vaithilingam2025semanticcommit}
\bibfield{author}{\bibinfo{person}{Priyan Vaithilingam},
  \bibinfo{person}{Munyeong Kim}, \bibinfo{person}{Frida-Cecilia
  Acosta-Parenteau}, \bibinfo{person}{Daniel Lee}, \bibinfo{person}{Amine
  Mhedhbi}, \bibinfo{person}{Elena~L. Glassman}, {and} \bibinfo{person}{Ian
  Arawjo}.} \bibinfo{year}{2025}\natexlab{}.
\newblock \showarticletitle{Semantic Commit: Helping Users Update Intent
  Specifications for {AI} Memory at Scale}. In
  \bibinfo{booktitle}{\emph{Proceedings of the 38th Annual ACM Symposium on
  User Interface Software and Technology}}. \bibinfo{publisher}{Association for
  Computing Machinery}.
\newblock
\href{https://doi.org/10.1145/3746059.3747778}{doi:\nolinkurl{10.1145/3746059.3747778}}


\bibitem[Wang et~al\mbox{.}(2023)]%
        {wang2023voyager}
\bibfield{author}{\bibinfo{person}{Guanzhi Wang}, \bibinfo{person}{Yuqi Xie},
  \bibinfo{person}{Yunfan Jiang}, \bibinfo{person}{Ajay Mandlekar},
  \bibinfo{person}{Chaowei Xiao}, \bibinfo{person}{Yuke Zhu},
  \bibinfo{person}{Linxi Fan}, {and} \bibinfo{person}{Anima Anandkumar}.}
  \bibinfo{year}{2023}\natexlab{}.
\newblock \bibinfo{title}{Voyager: An Open-Ended Embodied Agent with Large
  Language Models}.
\newblock
\href{https://doi.org/10.48550/ARXIV.2305.16291}{doi:\nolinkurl{10.48550/ARXIV.2305.16291}}


\bibitem[Wang et~al\mbox{.}(2024)]%
        {wang2024fair}
\bibfield{author}{\bibinfo{person}{Peiyi Wang}, \bibinfo{person}{Lei Li},
  \bibinfo{person}{Liang Chen}, \bibinfo{person}{Zefan Cai},
  \bibinfo{person}{Dawei Zhu}, \bibinfo{person}{Binghuai Lin},
  \bibinfo{person}{Yunbo Cao}, \bibinfo{person}{Lingpeng Kong},
  \bibinfo{person}{Qi Liu}, \bibinfo{person}{Tianyu Liu}, {and}
  \bibinfo{person}{Zhifang Sui}.} \bibinfo{year}{2024}\natexlab{}.
\newblock \showarticletitle{Large Language Models are not Fair Evaluators}. In
  \bibinfo{booktitle}{\emph{Proceedings of the 62nd Annual Meeting of the
  Association for Computational Linguistics (Volume 1: Long Papers)}}.
  \bibinfo{publisher}{Association for Computational Linguistics},
  \bibinfo{pages}{9440--9450}.
\newblock
\href{https://doi.org/10.18653/v1/2024.acl-long.511}{doi:\nolinkurl{10.18653/v1/2024.acl-long.511}}


\bibitem[Wang et~al\mbox{.}(2025)]%
        {wang2025agentworkflow}
\bibfield{author}{\bibinfo{person}{Zora~Zhiruo Wang}, \bibinfo{person}{Jiayuan
  Mao}, \bibinfo{person}{Daniel Fried}, {and} \bibinfo{person}{Graham Neubig}.}
  \bibinfo{year}{2025}\natexlab{}.
\newblock \showarticletitle{Agent Workflow Memory}. In
  \bibinfo{booktitle}{\emph{Proceedings of the 42nd International Conference on
  Machine Learning}} \emph{(\bibinfo{series}{Proceedings of Machine Learning
  Research}, Vol.~\bibinfo{volume}{267})}. \bibinfo{publisher}{PMLR},
  \bibinfo{pages}{63897--63911}.
\newblock
\urldef\tempurl%
\url{https://proceedings.mlr.press/v267/wang25bx.html}
\showURL{%
\tempurl}


\bibitem[Wilcoxon(1945)]%
        {wilcoxon1945individual}
\bibfield{author}{\bibinfo{person}{Frank Wilcoxon}.}
  \bibinfo{year}{1945}\natexlab{}.
\newblock \showarticletitle{Individual Comparisons by Ranking Methods}.
\newblock \bibinfo{journal}{\emph{Biometrics Bulletin}} \bibinfo{volume}{1},
  \bibinfo{number}{6} (\bibinfo{year}{1945}), \bibinfo{pages}{80--83}.
\newblock
\href{https://doi.org/10.2307/3001968}{doi:\nolinkurl{10.2307/3001968}}


\bibitem[Xiong et~al\mbox{.}(2026)]%
        {xiong2026memory}
\bibfield{author}{\bibinfo{person}{Zidi Xiong}, \bibinfo{person}{Yuping Lin},
  \bibinfo{person}{Wenya Xie}, \bibinfo{person}{Pengfei He},
  \bibinfo{person}{Zirui Liu}, \bibinfo{person}{Jiliang Tang},
  \bibinfo{person}{Himabindu Lakkaraju}, {and} \bibinfo{person}{Zhen Xiang}.}
  \bibinfo{year}{2026}\natexlab{}.
\newblock \showarticletitle{How Memory Management Impacts {LLM} Agents: An
  Empirical Study of Experience-Following Behavior}. In
  \bibinfo{booktitle}{\emph{Proceedings of the 64th Annual Meeting of the
  Association for Computational Linguistics (Volume 1: Long Papers)}}.
  \bibinfo{publisher}{Association for Computational Linguistics},
  \bibinfo{pages}{623--645}.
\newblock
\href{https://doi.org/10.18653/v1/2026.acl-long.27}{doi:\nolinkurl{10.18653/v1/2026.acl-long.27}}


\bibitem[Yang et~al\mbox{.}(2026)]%
        {yang2026gse}
\bibfield{author}{\bibinfo{person}{Chen Yang}, \bibinfo{person}{Jiashuo Tian},
  \bibinfo{person}{Ziqi Wang}, \bibinfo{person}{Xinyin Liu},
  \bibinfo{person}{Meiru Ye}, {and} \bibinfo{person}{Junjie Chen}.}
  \bibinfo{year}{2026}\natexlab{}.
\newblock \bibinfo{title}{Learning Globally Reusable Skills for Coding Agents}.
\newblock
\href{https://doi.org/10.48550/ARXIV.2608.06153}{doi:\nolinkurl{10.48550/ARXIV.2608.06153}}


\bibitem[Yang et~al\mbox{.}(2024)]%
        {yang2024sweagent}
\bibfield{author}{\bibinfo{person}{John Yang}, \bibinfo{person}{Carlos
  Jimenez}, \bibinfo{person}{Alexander Wettig}, \bibinfo{person}{Kilian
  Lieret}, \bibinfo{person}{Shunyu Yao}, \bibinfo{person}{Karthik Narasimhan},
  {and} \bibinfo{person}{Ofir Press}.} \bibinfo{year}{2024}\natexlab{}.
\newblock \showarticletitle{SWE-agent: Agent-Computer Interfaces Enable
  Automated Software Engineering}. In \bibinfo{booktitle}{\emph{Advances in
  Neural Information Processing Systems}},
  \bibfield{editor}{\bibinfo{person}{A.~Globerson},
  \bibinfo{person}{L.~Mackey}, \bibinfo{person}{D.~Belgrave},
  \bibinfo{person}{A.~Fan}, \bibinfo{person}{U.~Paquet},
  \bibinfo{person}{J.~Tomczak}, {and} \bibinfo{person}{C.~Zhang}} (Eds.),
  Vol.~\bibinfo{volume}{37}. \bibinfo{publisher}{Curran Associates, Inc.},
  \bibinfo{pages}{50528--50652}.
\newblock
\href{https://doi.org/10.52202/079017-1601}{doi:\nolinkurl{10.52202/079017-1601}}


\bibitem[Yao et~al\mbox{.}(2024)]%
        {yao2024taubench}
\bibfield{author}{\bibinfo{person}{Shunyu Yao}, \bibinfo{person}{Noah Shinn},
  \bibinfo{person}{Pedram Razavi}, {and} \bibinfo{person}{Karthik Narasimhan}.}
  \bibinfo{year}{2024}\natexlab{}.
\newblock \bibinfo{title}{$\tau$-bench: A Benchmark for Tool-Agent-User
  Interaction in Real-World Domains}.
\newblock
\href{https://doi.org/10.48550/ARXIV.2406.12045}{doi:\nolinkurl{10.48550/ARXIV.2406.12045}}


\bibitem[Yen and Zhao(2024)]%
        {yen2024memolet}
\bibfield{author}{\bibinfo{person}{Ryan Yen} {and} \bibinfo{person}{Jian
  Zhao}.} \bibinfo{year}{2024}\natexlab{}.
\newblock \showarticletitle{Memolet: Reifying the Reuse of User-{AI}
  Conversational Memories}. In \bibinfo{booktitle}{\emph{Proceedings of the
  37th Annual ACM Symposium on User Interface Software and Technology}}.
  \bibinfo{publisher}{Association for Computing Machinery}.
\newblock
\href{https://doi.org/10.1145/3654777.3676388}{doi:\nolinkurl{10.1145/3654777.3676388}}


\bibitem[Yu et~al\mbox{.}(2026)]%
        {yu2026skilladaptor}
\bibfield{author}{\bibinfo{person}{Zhuoyun Yu}, \bibinfo{person}{Xin Xie},
  \bibinfo{person}{Wuguannan Yao}, \bibinfo{person}{Chenxi Wang},
  \bibinfo{person}{Lei Liang}, \bibinfo{person}{Xiang Qi}, {and}
  \bibinfo{person}{Shumin Deng}.} \bibinfo{year}{2026}\natexlab{}.
\newblock \bibinfo{title}{{SkillAdaptor}: Self-Adapting Skills for {LLM} Agents
  from Trajectories}.
\newblock
\href{https://doi.org/10.48550/ARXIV.2606.01311}{doi:\nolinkurl{10.48550/ARXIV.2606.01311}}


\bibitem[Zhang et~al\mbox{.}(2026)]%
        {zhang2026ace}
\bibfield{author}{\bibinfo{person}{Qizheng Zhang}, \bibinfo{person}{Changran
  Hu}, \bibinfo{person}{Shubhangi Upasani}, \bibinfo{person}{Boyuan Ma},
  \bibinfo{person}{Fenglu Hong}, \bibinfo{person}{Vamsidhar Kamanuru},
  \bibinfo{person}{Jay Rainton}, \bibinfo{person}{Chen Wu},
  \bibinfo{person}{Mengmeng Ji}, \bibinfo{person}{Hanchen Li},
  \bibinfo{person}{Urmish Thakker}, \bibinfo{person}{James Zou}, {and}
  \bibinfo{person}{Kunle Olukotun}.} \bibinfo{year}{2026}\natexlab{}.
\newblock \showarticletitle{Agentic Context Engineering: Evolving Contexts for
  Self-Improving Language Models}. In \bibinfo{booktitle}{\emph{The Fourteenth
  International Conference on Learning Representations}}.
\newblock
\urldef\tempurl%
\url{https://openreview.net/forum?id=eC4ygDs02R}
\showURL{%
\tempurl}


\bibitem[Zhang et~al\mbox{.}(2024)]%
        {zhang2024memoanalyzer}
\bibfield{author}{\bibinfo{person}{Shuning Zhang}, \bibinfo{person}{Lyumanshan
  Ye}, \bibinfo{person}{Xin Yi}, \bibinfo{person}{Jingyu Tang},
  \bibinfo{person}{Bo Shui}, \bibinfo{person}{Haobin Xing},
  \bibinfo{person}{Pengfei Liu}, {and} \bibinfo{person}{Hewu Li}.}
  \bibinfo{year}{2024}\natexlab{}.
\newblock \bibinfo{title}{{``Ghost of the Past''}: Identifying and Resolving
  Privacy Leakage from {LLM}'s Memory through Proactive User Interaction}.
\newblock
\href{https://doi.org/10.48550/ARXIV.2410.14931}{doi:\nolinkurl{10.48550/ARXIV.2410.14931}}


\bibitem[Zhang et~al\mbox{.}(2025)]%
        {zhang2025memorysurvey}
\bibfield{author}{\bibinfo{person}{Zeyu Zhang}, \bibinfo{person}{Quanyu Dai},
  \bibinfo{person}{Xiaohe Bo}, \bibinfo{person}{Chen Ma}, \bibinfo{person}{Rui
  Li}, \bibinfo{person}{Xu Chen}, \bibinfo{person}{Jieming Zhu},
  \bibinfo{person}{Zhenhua Dong}, {and} \bibinfo{person}{Ji-Rong Wen}.}
  \bibinfo{year}{2025}\natexlab{}.
\newblock \showarticletitle{A Survey on the Memory Mechanism of Large Language
  Model-based Agents}.
\newblock \bibinfo{journal}{\emph{ACM Transactions on Information Systems}}
  \bibinfo{volume}{43}, \bibinfo{number}{6}, Article \bibinfo{articleno}{155}
  (\bibinfo{year}{2025}), \bibinfo{numpages}{47}~pages.
\newblock
\href{https://doi.org/10.1145/3748302}{doi:\nolinkurl{10.1145/3748302}}


\bibitem[Zhao et~al\mbox{.}(2024)]%
        {zhao2024expel}
\bibfield{author}{\bibinfo{person}{Andrew Zhao}, \bibinfo{person}{Daniel
  Huang}, \bibinfo{person}{Quentin Xu}, \bibinfo{person}{Matthieu Lin},
  \bibinfo{person}{Yong-Jin Liu}, {and} \bibinfo{person}{Gao Huang}.}
  \bibinfo{year}{2024}\natexlab{}.
\newblock \showarticletitle{{ExpeL}: {LLM} Agents Are Experiential Learners}.
\newblock \bibinfo{journal}{\emph{Proceedings of the AAAI Conference on
  Artificial Intelligence}} \bibinfo{volume}{38}, \bibinfo{number}{17}
  (\bibinfo{date}{March} \bibinfo{year}{2024}), \bibinfo{pages}{19632--19642}.
\newblock
\showISSN{2159-5399}
\href{https://doi.org/10.1609/aaai.v38i17.29936}{doi:\nolinkurl{10.1609/aaai.v38i17.29936}}


\bibitem[Zheng et~al\mbox{.}(2023)]%
        {zheng2023judging}
\bibfield{author}{\bibinfo{person}{Lianmin Zheng}, \bibinfo{person}{Wei-Lin
  Chiang}, \bibinfo{person}{Ying Sheng}, \bibinfo{person}{Siyuan Zhuang},
  \bibinfo{person}{Zhanghao Wu}, \bibinfo{person}{Yonghao Zhuang},
  \bibinfo{person}{Zi Lin}, \bibinfo{person}{Zhuohan Li},
  \bibinfo{person}{Dacheng Li}, \bibinfo{person}{Eric~P. Xing},
  \bibinfo{person}{Hao Zhang}, \bibinfo{person}{Joseph~E. Gonzalez}, {and}
  \bibinfo{person}{Ion Stoica}.} \bibinfo{year}{2023}\natexlab{}.
\newblock \showarticletitle{Judging {LLM}-as-a-Judge with {MT}-Bench and
  Chatbot Arena}. In \bibinfo{booktitle}{\emph{Advances in Neural Information
  Processing Systems}}, Vol.~\bibinfo{volume}{36}.
  \bibinfo{pages}{46595--46623}.
\newblock
\href{https://doi.org/10.52202/075280-2020}{doi:\nolinkurl{10.52202/075280-2020}}


\bibitem[Zhou et~al\mbox{.}(2025)]%
        {zhou-etal-2025-rulearena}
\bibfield{author}{\bibinfo{person}{Ruiwen Zhou}, \bibinfo{person}{Wenyue Hua},
  \bibinfo{person}{Liangming Pan}, \bibinfo{person}{Sitao Cheng},
  \bibinfo{person}{Xiaobao Wu}, \bibinfo{person}{En Yu}, {and}
  \bibinfo{person}{William~Yang Wang}.} \bibinfo{year}{2025}\natexlab{}.
\newblock \showarticletitle{{R}ule{A}rena: A Benchmark for Rule-Guided
  Reasoning with {LLM}s in Real-World Scenarios}. In
  \bibinfo{booktitle}{\emph{Proceedings of the 63rd Annual Meeting of the
  Association for Computational Linguistics (Volume 1: Long Papers)}},
  \bibfield{editor}{\bibinfo{person}{Wanxiang Che}, \bibinfo{person}{Joyce
  Nabende}, \bibinfo{person}{Ekaterina Shutova}, {and}
  \bibinfo{person}{Mohammad~Taher Pilehvar}} (Eds.).
  \bibinfo{publisher}{Association for Computational Linguistics},
  \bibinfo{address}{Vienna, Austria}, \bibinfo{pages}{550--572}.
\newblock
\showISBNx{979-8-89176-251-0}
\href{https://doi.org/10.18653/v1/2025.acl-long.27}{doi:\nolinkurl{10.18653/v1/2025.acl-long.27}}


\end{thebibliography}

\end{document}